\documentclass[a4paper,11pt]{article}
\pdfoutput=1 
\usepackage{jheppub} 
\usepackage[T1]{fontenc} 
\usepackage{color}

\def \be {\begin{equation}}
\def \ee {\end{equation}}
\def \ba {\begin{aligned}}
\def \ea {\end{aligned}}
\def \bea {\begin{eqnarray}}
\def \eea {\end{eqnarray}}

\title{The Nishikawa line of charged AdS black holes from radial distribution functions}

\author[a]{Conghua Liu,}
\author[b,*]{and Jin Wang \note[*]{Corresponding author.}}
\affiliation[a]{College of Physics, Jilin University, Changchun 130022, China}
\emailAdd{liuch2026@jlu.edu.cn}
\affiliation[b]{Department of Chemistry and Department of Physics and Astronomy, State University of New York at Stony Brook, Stony Brook, New York 11794, USA}
\emailAdd{jin.wang.1@stonybrook.edu}

\abstract{Extended black hole thermodynamics suggests that charged anti-de Sitter (AdS) black holes can undergo a van der Waals-like phase transition. Although the phase behavior below the critical point has been extensively studied, the supercritical regime beyond the critical point remains relatively unexplored. In this regime, a natural question arises as to whether a crossover line exists that distinguishes the behavior characteristic of small black holes from that of large black holes, analogous to the phase coexistence line below the critical point. Previous studies have primarily investigated such crossover lines using macroscopic thermodynamic quantities, such as the thermodynamic response functions. However, whether a corresponding line can be identified from a microscopic perspective, particularly through the effective interaction potential between the underlying black hole molecules, remains an open question. Here, we address this question by introducing the Nishikawa line, defined as the locus of local maxima of the static structure factor \(S(0)\) at zero wave number. We calculate \(S(0)\) from the radial distribution function, which is obtained from the effective microscopic potential between the black hole molecules. We first examine a previously proposed potential and find that the maxima of \(S(0)\) along the critical isotherm and the critical isobar occur in the vicinity of, but do not coincide with, the critical point. We then propose a modified potential for which the maxima along both thermodynamic paths are located at the critical point. Below the critical point, the radial distribution function exhibits a discontinuous change across the phase coexistence line, consistent with the discontinuity in the molecular number density. Above the critical point, the discontinuity in the radial distribution function disappears owing to the single-phase nature of the supercritical regime. Nevertheless, the Nishikawa line provides a continuous extension of the phase coexistence line into the supercritical regime. More importantly, one Nishikawa line obtained using the modified interaction potential along isothermal and isobaric paths exhibits good agreement with the corresponding Widom lines derived from macroscopic thermodynamics, while two Nishikawa lines emerge along paths parallel to the critical isochore and obey the same near-critical scaling laws as the \(L^{\pm}\) lines. Our results establish a connection between the microscopic structural properties and macroscopic thermodynamic behavior of the charged AdS black holes.}

\begin{document}

\maketitle

\flushbottom

\section{Introduction}

In recent years, black hole thermodynamics in the extended phase space, also known as black hole chemistry, has become an active area of research~\cite{PA,PB}. In this framework, the cosmological constant is interpreted as the thermodynamic pressure, with its conjugate quantity identified as the thermodynamic volume, and both are incorporated into the first law of black hole thermodynamics~\cite{PC,PD,PE,PF}. This extension substantially enriches the phase structure of black hole systems, allowing their equations of state to be formulated and their phase behavior to be investigated in close analogy with ordinary thermodynamic systems. For example, the Schwarzschild-AdS black hole exhibits the Hawking–Page phase transition, which can be interpreted as a confinement/deconfinement phase transition in AdS/CFT correspondence~\cite{PG}. Furthermore, charged AdS black holes exhibit a small/large black hole phase transition analogous to the liquid–gas phase transition of a van der Waals fluid, and the two systems share the same critical exponents~\cite{PF,PH,PI}. Specifically, the first-order phase transition between small and large black holes occurs below the critical temperature. Along the corresponding phase coexistence line, these two distinct black hole states coexist in thermodynamic equilibrium. The coexistence line terminates at a critical point, where the two states merge into a single state and the phase transition becomes second order.

The phase behavior of charged AdS black holes below the critical point has been extensively investigated. In particular, Maxwell's equal-area law has been employed to determine the phase coexistence curve associated with the first-order phase transition between small and large black holes, while the spinodal curves have been identified from thermodynamic stability conditions, marking the limits of metastability~\cite{PJ,PK,PL}. Together, these curves characterize the phase structure of charged AdS black holes and provide a useful framework 
for identifying various phase behaviors of black hole systems in the subcritical regime~\cite{PM,PN,PO,PP,PQ}. Beyond conventional thermodynamic analyses, the first-order
derivative of the generalized free energy with respect to the
horizon radius has been employed to construct a vector
field~\cite{APR,APS,APT,APU,APV,APW,APX,APY,APZ,AQA,AQB,AQC,AQD,AQE,AQF,AQG,AQH}.
The extrema of the generalized free energy landscape correspond
to on-shell black hole states, with local maxima and minima
representing thermodynamically unstable and stable black hole
states, respectively~\cite{AQO,AQP}. By exploiting this property, these on-shell black hole states can be
interpreted as topological defects of the vector field.
Further calculations show that the winding number of each
topological defect is determined by the sign of the second-order
derivative of the generalized free energy with respect to the
horizon radius. Consequently, positive and negative winding
numbers correspond to locally thermodynamically stable and
unstable black hole states, respectively, while the total
topological number provides a means of classifying black hole
systems. Topological approaches have also been developed to identify and characterize the critical points of black hole phase transitions~\cite{AQI,AQJ,AQK,AQL,AQM,AQN}. Furthermore, investigations of black hole phase transitions in the subcritical regime are not limited to thermodynamic properties but have also been extended to phase transition dynamics. In recent years, the generalized free energy landscape has also been employed to formulate the stochastic dynamics of black hole phase transitions in terms of the Fokker–Planck or Langevin equation~\cite{AQO,AQP,AQQ,AQR,AQS,AQT,AQU,AQV,AQW,AQX,AQZ,BAA,BAB}. Within this framework, thermal fluctuations can drive the system to overcome the free energy barrier associated with the unstable intermediate black hole state, thereby inducing transitions between small and large black hole states. By calculating the mean and variance of the first-passage time, both the characteristic timescales of these transitions and their kinetic fluctuations have been elucidated. Moreover, the path integral formalism has been employed to identify the most probable transition paths between small and large black hole states~\cite{BAC,BAD}. Related theoretical investigations have also explored black hole dynamics using Kramers escape rate theory and analytical solutions of the Fokker–Planck equation in thermal potentials~\cite{BAE,BAF,BAG,BAH,BAI}. More recently, a comprehensive stochastic thermodynamic framework for black hole phase transitions has been established, within which the integral fluctuation theorem and the Jarzynski equality have been derived, and stochastic black hole heat engines have been constructed~\cite{BKKAJ}.

Despite these extensive investigations of black hole phase transitions in the subcritical regime from thermodynamic, topological, and dynamical perspectives, the phase behavior of charged AdS black holes beyond the critical point remains relatively unexplored. Unlike in the subcritical regime, where small and large black hole phases are separated by a well-defined phase coexistence curve, thermodynamic quantities vary continuously in the supercritical regime owing to the absence of a genuine phase transition. A natural question therefore arises as to whether a crossover line can be identified in the supercritical regime to distinguish small-black-hole-like behavior from large-black-hole-like behavior. In recent years, several studies have addressed this question from different perspectives. For example, Zhao et al. characterized the supercritical crossover using the scaled variance, skewness, and kurtosis derived from the Gibbs free energy, identifying the Widom line through the maxima of the scaled variance and the Frenkel line through the dynamical behavior of quasinormal modes~\cite{BAJ}. From the perspective of stochastic dynamics, Li et al. investigated critical slowing down near the spinodal and critical points and identified a kinetic crossover line from the maxima of the autocorrelation time, which closely agrees with the Widom line determined from the maxima of the isobaric heat capacity~\cite{BAL}. Xu and Mann extended Lee–Yang phase transition theory to black hole thermodynamics and identified the Widom line by projecting complex Lee–Yang zeros onto the real thermodynamic phase plane~\cite{BAK}. Wang et al. further identified two supercritical crossover lines, $L^+$ and $L^-$, by locating the maxima of the isothermal compressibility along thermodynamic paths parallel to the critical isochore~\cite{BAM}. These two lines divide the supercritical regime into three distinct regions and exhibit universal scaling behavior near the critical point, further extending the analogy between black holes and ordinary fluids into the supercritical regime. 

It should be noted that, owing to the absence of a genuine phase transition in the supercritical regime, the definition of crossover lines is not unique and generally depends on the physical quantities and thermodynamic paths employed to identify them. Although the aforementioned studies have provided valuable insights into the supercritical behavior of black holes, they have mainly characterized the crossover lines using macroscopic thermodynamic quantities or dynamical observables. Whether such crossover behavior can be identified directly from an effective microscopic description remains an open question. 

According to Boltzmann's statistical interpretation
of thermodynamics, ``If you can heat it, it has microscopic structure.'' As a thermodynamic system, a black hole is also expected to possess an underlying microscopic structure. In Ref.~\cite{BAN}, the possible microscopic structure of charged AdS black holes is explored from a thermodynamic perspective by introducing an effective number density of black hole molecules, $n=1/v$, to characterize their microscopic degrees of freedom. They found that the molecular number density undergoes a discontinuous change when the black hole system crosses the small/large black hole coexistence curve, accompanied by a nonvanishing latent heat. In addition, Ruppeiner geometry provides a powerful tool for exploring the microscopic interactions of black hole molecules~\cite{BAO,BAP,BAQ,BAR,BAS,BAT,BAU}. Based on thermodynamic fluctuation theory, Ruppeiner geometry introduces a Riemannian metric in the thermodynamic parameter space, with the metric components given by the negative Hessian of the entropy with respect to the relevant thermodynamic variables. The associated thermodynamic scalar curvature $R$ provides information about the effective interactions among microscopic degrees of freedom. In particular, a positive (negative) scalar curvature is generally associated with dominant repulsive (attractive) interactions, while a vanishing curvature corresponds to an ideal-gas-like system. Applying this framework to charged AdS black holes reveals that their effective intermolecular interactions are characterized by short-range repulsion and long-range attraction, a pattern that can be qualitatively captured by the Lennard–Jones potential. In this context, the Lennard–Jones potential has been employed as an effective description of interactions among black hole molecules, establishing a correspondence between the behavior of the resulting intermolecular force and the Ruppeiner scalar curvature along the phase coexistence curve~\cite{BAV}. Furthermore, several studies have explored effective intermolecular potentials for black hole molecules using Ruppeiner geometry, with the thermodynamic scalar curvature serving as a basis for determining the potential parameters and functional forms~\cite{BAW,BAX,BAY}.

However, the construction of an effective intermolecular potential is only a first step toward understanding the microscopic properties of black hole molecules. An important question is whether such an effective potential can adequately describe their spatial correlations, particularly in the vicinity of the critical point and in the supercritical regime. To address this issue, it is necessary to investigate the structural properties and spatial arrangements of
black hole molecules beyond the effective interaction potential itself. Here, the radial distribution function \(g(r)\) provides a direct characterization of the spatial correlations between microscopic constituents and reveals their relative
radial arrangements, while the static structure factor \(S(k)\), obtained from its Fourier transform, describes density fluctuations at different length scales~\cite{BAY,BAZ,BBA}. In particular, the zero-wave-number limit \(S(0)\) characterizes long-wavelength density fluctuations, which become increasingly important near the critical point. Since such fluctuations can remain enhanced even beyond the critical point, the local maxima of \(S(0)\) along different thermodynamic paths may provide a microscopic criterion for identifying the supercritical crossover. We refer to the locus of these maxima as the Nishikawa line~\cite{BBC,BBD,BBE,BBF}.

In this work, we investigate the microscopic structural properties and supercritical crossover behavior of charged AdS black holes by calculating the radial distribution function and the corresponding static structure factor from an effective Lennard–Jones interaction potential. The radial distribution function is obtained numerically within the Percus–Yevick approximation~\cite{BAY,BBG,BBH,BBI,BBJ}. We first examine the previously proposed Lennard–Jones potential, whose parameters are determined by matching the critical properties of charged AdS black holes to those of a van der Waals fluid. We find that, although this potential captures some qualitative features of the microscopic structure, the maxima of \(S(0)\) along the critical isotherm and critical isobar do not exactly coincide with the critical point. Moreover, for thermodynamic paths parallel to the critical isochore, the resulting crossover lines fail to reproduce the expected near-critical scaling behavior, as they do 
not properly converge to the critical point. These observations motivate us to reconsider the determination of the effective potential parameters by incorporating the critical properties.

Specifically, we retain the functional form of the Lennard–Jones potential and the mean-field constraint on the attractive interaction, while treating the effective occupancy fraction as an adjustable parameter. We determine this parameter by requiring that \(S(0)\) reach a local maximum at the critical point along both the critical isotherm and the critical isobar. Using the resulting modified potential, we further investigate the radial distribution functions of coexisting small and large black holes below the critical point, as well as the structural properties at the critical point. We then extend the analysis to the supercritical regime and examine the Nishikawa lines along isothermal, isobaric, and critical-isochore-parallel paths. We find that the Nishikawa lines obtained from the effective interaction potential between black hole molecules exhibit good agreement with the Widom lines determined from macroscopic thermodynamic response functions, revealing a close connection between the microscopic interactions and macroscopic supercritical behavior of charged AdS black holes. In particular, we find that the two Nishikawa lines obtained along thermodynamic paths parallel to the critical isochore exhibit the same near-critical scaling exponent of $3/2$ as the previously established $L^+$ and $L^-$ lines determined from the maxima of the isothermal compressibility~\cite{BAM}, although with a different scaling prefactor of approximately $0.101$. These results establish a microscopic--macroscopic connection between the effective intermolecular interactions and the supercritical crossover behavior of charged AdS black holes.

The remainder of this paper is organized as follows. In Sec.~\ref{ToCABHiEPS}, we review the thermodynamics of charged AdS black holes in the extended phase space. In Sec.~\ref{TradialDF}, we introduce the radial distribution function and describe its numerical calculation within the Percus–Yevick approximation. In Sec.~\ref{TstaticSFaZwn}, we introduce the static structure factor at zero wave number and its application to identifying the Nishikawa line. In Sec.~\ref{TPPIPO}, we investigate the microscopic structural properties and supercritical crossover behavior using the previously proposed interaction potential. In Sec.~\ref{TMIPBOCP}, we construct a modified interaction potential based on the critical properties and investigate the resulting radial distribution functions, Nishikawa lines, and their near-critical scaling behavior. Section~\ref{conanddiss} presents our conclusions and discussions. Finally, Appendix~\ref{AppendixPY} presents a detailed derivation of the Percus--Yevick integro-differential equation used to calculate the radial distribution function, while Appendix~\ref{fxt:construction} provides a detailed description of the methods used to obtain the various supercritical crossover lines for comparison with the Nishikawa lines in Fig.~\ref{Fig12}.

\section{Thermodynamics of Charged AdS Black Holes in Extended Phase Space}
\label{ToCABHiEPS}
The metric of the charged AdS black hole is written as
\be
\ba
\label{eq1}
ds^2=-f(r)dt^2+\frac{dr^2}{f(r)}+r^2d\theta^2+r^2\sin^2\theta d\phi^2,
\ea
\ee
where $f(r)$ is given by
\be
\ba
\label{eq2}
f(r)=1-\frac{2m}{r}+\frac{Q^2}{r^2}+\frac{r^2}{l^2}.
\ea
\ee
Here, $m$ is the black hole mass, $Q$ is the black hole charge, and $l=\sqrt{-3/\Lambda}$ is the AdS curvature radius with $\Lambda$ being the negative cosmological constant. 

The event horizon radius $r_h$ is determined by the largest root of $f(r_h)=0$. Using this equation yields the black hole mass as
\be
\ba
\label{eq3}
m=\frac{r_h}{2}+\frac{r_h^3}{2l^2}+\frac{Q^2}{2r_h}.
\ea
\ee
The Hawking temperature can then be expressed as
\be
\ba
\label{eq4}
T=\frac{f'(r)|_{r=r_h}}{4\pi}=\frac{1}{4\pi r_h}+\frac{3r_h}{4\pi l^2}-\frac{Q^2}{4\pi r_h^3}.
\ea
\ee
In the extended phase space, the cosmological constant is related to the thermodynamic pressure     $P$ as $\Lambda=-8\pi P$. Substituting it into the Hawking temperature expression~(\ref{eq4}), we can obtain the equation of state
\be
\ba
\label{eq5}
P=\frac{T}{v}-\frac{1}{2\pi v^2}+\frac{2Q^2}{\pi v^4},
\ea
\ee
where $v=2r_h$ is the black hole specific volume. This equation of state is similar to that of a van der Waals fluid, and the two systems exhibit many similarities in their thermodynamic behavior. Both systems exhibit swallowtail behavior in their Gibbs free energy diagrams, indicating the presence of a first-order phase transition. Moreover, both systems possess a critical point at which the first-order phase transition becomes second order, and they share the same critical exponents.

\begin{figure}[t]
\includegraphics[width=0.5\textwidth]{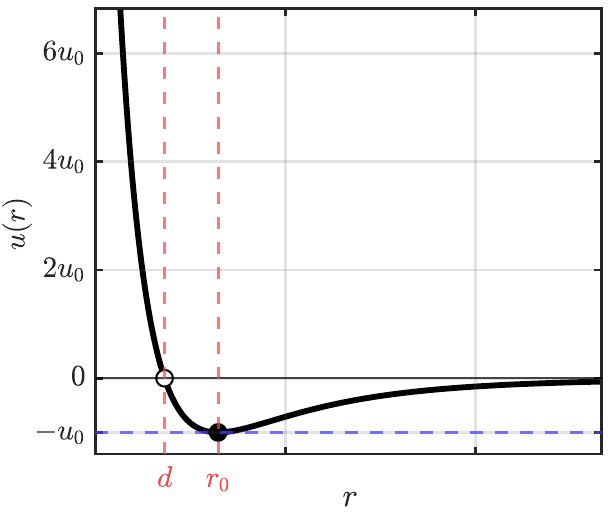}
\centering
\caption{The Lennard–Jones 12–6 potential. The potential vanishes at $r=d$ and reaches its minimum value of $-u_0$ at $r=r_0=2^{1/6}d$.}
\label{Fig1}
\end{figure}

At the microscopic level, Ref.~\cite{BAN} proposed a black hole molecular model to describe the microscopic structure of charged AdS black holes and introduced the molecular number density to characterize their microscopic degrees of freedom. In addition, the Ruppeiner geometry is based on the theory of thermodynamic fluctuations and provides a geometric approach to investigating the effective interactions between these microscopic constituents~\cite{BAO,BAP,BAQ,BAR,BAS,BAT,BAU}. In this framework, the sign of the thermodynamic scalar curvature is commonly used to characterize the dominant nature of microscopic interactions, with positive and negative curvature indicating repulsive and attractive interactions, respectively. For charged AdS black holes, the Ruppeiner scalar curvature is found to be positive in the small-volume regime and negative in the large-volume regime, suggesting that repulsive and attractive interactions dominate in these respective regimes~\cite{BAO}. Such interaction characteristics 
are qualitatively consistent with the short-range repulsion and long-range attraction of the Lennard--Jones potential. Motivated by this correspondence, we adopt a Lennard--Jones 12--6 potential as the phenomenological interaction potential between black hole molecules~\cite{BAV,BAW,BAX,BAY}:
\be
\ba
\label{eq6}
u(r)=4u_0\left[\left(\frac{d}{r}\right)^{12}-\left(\frac{d}{r}\right)^6\right].
\ea
\ee
Here, $r$ denotes the separation between two black hole molecules, $u_0$ characterizes the interaction strength, and $d$ represents the effective molecular diameter at which the potential vanishes. At $r=r_0=2^{1/6}d$, the potential reaches its minimum value of $-u_0$, where the attractive and repulsive forces balance each other. The interaction potential is plotted in Fig.~\ref{Fig1}. Here, repulsive interactions dominate at separations smaller than $r_0=2^{1/6}d$, while attractive interactions dominate at larger separations. This behavior is qualitatively consistent with the results obtained from the Ruppeiner geometry of the charged AdS black holes.

\section{The Radial Distribution Function}
\label{TradialDF}

As suggested in Ref.~\cite{BAN}, black hole molecules can be regarded as the microscopic constituents of charged AdS black holes, while the equation of state describes their macroscopic thermodynamic behavior. In this context, the radial distribution function provides a bridge between the microscopic structure and macroscopic thermodynamic properties.

\begin{figure}[t]
\includegraphics[width=0.5\textwidth]{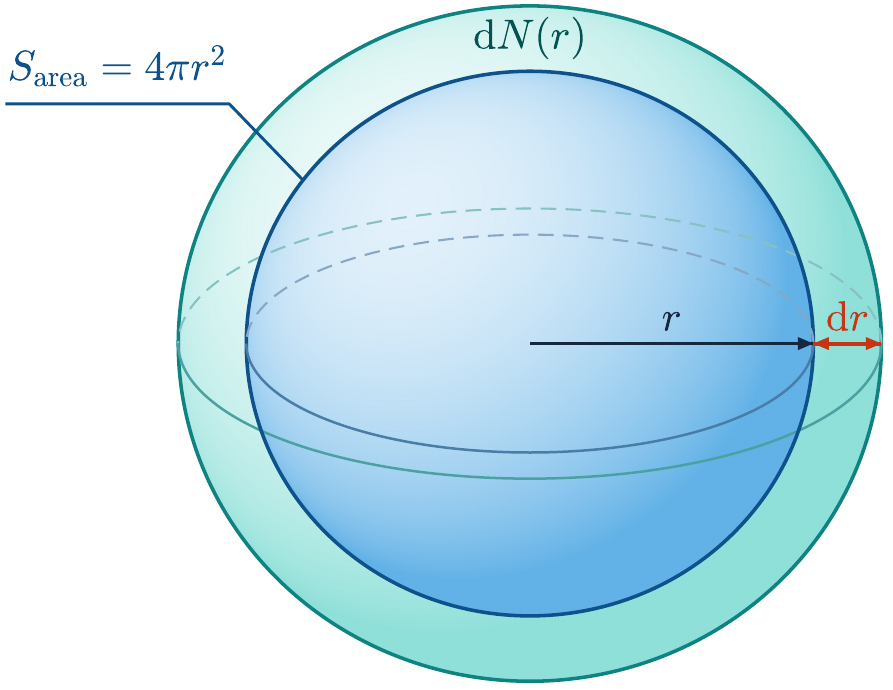}
\centering
\caption{Schematic illustration of the physical meaning of 
the radial distribution function $g(r)$. Here, $dr$ denotes 
the radial increment, $S_{\mathrm{area}}=4\pi r^2$ is the 
surface area of the sphere of radius $r$, and $dN(r)$ 
represents the average number of black hole molecules 
within the spherical shell between $r$ and $r+dr$. 
The quantity $\rho$ denotes the average number density 
of black hole molecules, while $\rho g(r)$ represents 
the local number density at a radial distance $r$ from 
a reference molecule. Accordingly, 
$dN(r)=4\pi r^2\rho g(r)\,dr$.}
\label{Figaz2}
\end{figure}

Specifically, the radial distribution function $g(r)$ characterizes the spatial distribution of black hole molecules as a function of their radial separation. Its physical meaning can be understood from the following relation~\cite{BAZ,BBA,BAY,BBG,BBH,BBI,BBJ}:
\begin{equation}
dN(r)=4\pi\rho g(r)r^2dr.
\end{equation}
Here, $\rho=1/v$ denotes the average number density of black hole molecules, and $dN(r)$ represents the average number of molecules within a spherical shell between $r$ and $r+dr$ around a reference molecule. As schematically illustrated in Fig.~\ref{Figaz2}, $4\pi r^2 dr$ represents the volume of the spherical shell, while $\rho g(r)$ denotes the local number 
density of black hole molecules at a radial distance $r$ from the reference molecule. Thus, $g(r)$ characterizes the local number density relative to the average number density. When $g(r)=1$, the molecules are distributed with the average number density $\rho$ at the corresponding separation, as in an ideal gas without intermolecular interactions. When $g(r)=0$, the probability of finding another molecule at that separation vanishes. Deviations from $g(r)=1$ indicate the presence of spatial correlations between molecules. Specifically, $g(r)<1$ indicates a reduced probability of finding another molecule, while $g(r)>1$ indicates an enhanced probability, relative to an uncorrelated distribution.

Since the spatial correlations and relative radial arrangements of molecules fundamentally depend on their microscopic interactions, the radial distribution function can be determined theoretically from the intermolecular interaction potential. However, obtaining an exact solution is generally challenging, and the Percus–Yevick (PY) approximation provides an effective approach to calculating the radial distribution function. Within this approximation, the radial distribution function can be obtained by solving the following integro-differential equations~\cite{BAZ,BBA,BAY,BBG,BBH,BBI,BBJ}:
\be
\ba
\label{eq10}
H'(r) =& 1 - 2\pi \rho \int_0^\infty \big[ 1 - e^{-\beta u(s)} \big] H(s) 
\Big[ H(s+r)\, e^{-\beta u(s+r)} \\
& + H(|s-r|)\, e^{-\beta u(|s-r|)}\,\frac{s-r}{|s-r|} - 2s \Big] ds,
\ea
\ee
\be
\ba
\label{eq11}
H(r) &= \int_0^r H'(t)\, dt,\\[1ex]
\ea
\ee
\be
\ba
\label{eq12}
H(r) &= r\,g(r)\,e^{\beta u(r)},
\ea
\ee
where $\beta=1/(k_{\text{B}}T)$. 
A detailed derivation of Eqs.~(\ref{eq10})--(\ref{eq12})
based on the Ornstein-Zernike equation and the
Percus--Yevick approximation is provided in
Appendix~\ref{AppendixPY}. Substituting Eq.~(\ref{eq6}) into the above equations, the radial distribution function can be obtained numerically using an iterative method. Specifically, the iterative procedure is given by
\be
\ba
H_{\mathrm{in}}^{(n+1)}(r)
=\alpha H_{\mathrm{in}}^{(n)}(r)
+(1-\alpha)H_{\mathrm{out}}^{(n)}(r),
\ea
\ee
where \(H_{\mathrm{in}}^{(n)}(r)\) and \(H_{\mathrm{out}}^{(n)}(r)\) denote the input and output functions of the \(n\)-th iteration, respectively, and \(H_{\mathrm{in}}^{(n+1)}(r)\) serves as the input for the subsequent iteration. The parameter \(\alpha\) is the relaxation factor, which is fixed at \(0.99\) throughout the numerical calculations. The iteration is terminated when the convergence criterion
\be
\ba
\max_r \left|H_{\mathrm{out}}^{(n)}(r)-H_{\mathrm{in}}^{(n)}(r)\right|<10^{-5}
\ea
\ee
is satisfied.

\section{The Static Structure Factor at Zero Wave Number}
\label{TstaticSFaZwn}

While the radial distribution function $g(r)$ describes the radial arrangement and spatial correlations of black hole molecules in real space, it is also useful to investigate how these correlations manifest themselves as density fluctuations at different spatial scales. For this purpose, we introduce the static structure factor $S(k)$, which characterizes the strength of density fluctuations in reciprocal space~\cite{BBC,BBD,BBE,BBF}.

Specifically, the static structure factor is related to the radial distribution function through the Fourier transform of the total correlation function $h(r)=g(r)-1$~\cite{BAZ,BBA}, namely,
\be
\ba
S(k)=1+4\pi\rho\int_0^\infty
[g(r)-1]\frac{\sin(kr)}{kr}r^2dr.
\ea
\ee
Here, $k$ denotes the wave number, which is related to the characteristic wavelength through $\lambda=2\pi/k$. Large wave numbers probe local molecular arrangements and short-range correlations, whereas small wave numbers probe collective density fluctuations over large spatial scales.

As the critical point is approached, the correlation length of density fluctuations increases, indicating that density fluctuations at increasingly distant positions become correlated. Consequently, the collective behavior of molecules becomes increasingly pronounced, leading to a significant enhancement of the static structure factor at small wave numbers. This makes the long-wavelength limit particularly useful for investigating critical phenomena.

Above the critical point, the distinction between the liquid and gas phases disappears, and the system can continuously evolve between liquid-like and gas-like states without undergoing a discontinuous phase transition. Nevertheless, pronounced density fluctuations may persist in the supercritical region. In particular, in the crossover region between
liquidlike and gaslike states, the density of the system can become highly sensitive to variations in thermodynamic parameters, accompanied by enhanced density fluctuations over large spatial scales. The maxima of these fluctuations therefore provide a physical criterion for identifying the supercritical crossover and determining the parameters that govern the strength of interactions between black hole molecules.

Motivated by these considerations, we focus on the zero-wave-number limit of the static structure factor, which is given by
\be
\ba
S(0)=\lim_{k\to0}S(k)
=1+4\pi\rho\int_0^\infty[g(r)-1]r^2dr.
\ea
\ee
This expression establishes a direct connection between the microscopic spatial correlations of black hole molecules and the strength of macroscopic density fluctuations in the long-wavelength limit. A larger value of $S(0)$ corresponds to stronger long-wavelength density fluctuations. Along a prescribed thermodynamic path parameterized by $s$, the states at which the long-wavelength density fluctuations attain a local maximum are determined by
\be
\ba
\frac{dS(0)}{ds}=0,
\qquad
\frac{d^2S(0)}{ds^2}<0.
\ea
\ee
The locus of these maxima in the $(T,P)$ plane defines the Nishikawa line. Since the locations of the maxima generally depend on the thermodynamic paths along which they are determined, different families of thermodynamic paths may yield distinct Nishikawa lines.

The supercritical crossover can also be characterized by the Widom lines obtained from the maxima of macroscopic thermodynamic response functions, such as the isothermal compressibility and the isobaric heat capacity. These crossover lines are generally closely related near the critical point but may deviate from one another farther into the supercritical region. In the present work, we determine the Nishikawa lines of charged AdS black holes from the radial distribution functions calculated using the effective intermolecular interaction potential. By comparing the resulting Nishikawa lines with the Widom lines obtained from macroscopic thermodynamic response functions, we investigate the connection between microscopic intermolecular interactions and macroscopic supercritical crossover behavior.

\section{The Previously Proposed Interaction Potential}
\label{TPPIPO}
We first investigate the microscopic structural properties of charged AdS black holes using the interaction potential previously proposed in Ref.~\cite{BAV}. Before presenting the numerical results, we briefly review how the potential parameters \(u_0\) and \(d\) in Eq. (\ref{eq6}) are determined. 

\subsection{Determination of the Interaction Potential Parameters}

The critical point of the charged AdS black hole is determined by the conditions~\cite{PF} 
\be
\ba
(\frac{\partial P}{\partial v})_T=0,\qquad (\frac{\partial^2P}{\partial v^2})_T=0,
\ea
\ee
which yields $(P_c,T_c,v_c)=(1/96\pi Q^2,\sqrt{6}/18\pi Q,2\sqrt{6}Q)$. For a van der Waals fluid, the critical point is given by $(P_c,T_c,v_c)=(a/27b^2,8a/27b,3b)$. By comparing the critical parameters of the two systems, one can obtain~\cite{PF}
\be
\ba
\label{eq7}
a=\frac{3}{4\pi},\qquad b=\frac{2\sqrt{6}}{3}Q.
\ea
\ee
Here, the parameter $b$ represents the minimum specific volume, at which the entire space is occupied by molecules. Thus, $b$ can be phenomenologically regarded as the effective volume of a single molecule. Meanwhile, the parameter $a$ characterizes the mean-field contribution of attractive intermolecular interactions.

Based on these considerations, the following relations are proposed in Ref.~\cite{BAV}: 
\be
\ba
\label{eq52}
b=d^3, \qquad a=-2\pi\int_{r_0}^{\infty}u(r)r^2dr.
\ea
\ee
Here, the first relation associates the excluded volume parameter $b$ with the characteristic molecular size $d$. The second relation relates the attraction parameter $a$ to the cumulative contribution of intermolecular attractive interactions. The lower integration limit $r_0$ corresponds to the equilibrium separation at which the interaction potential reaches its minimum and the intermolecular force vanishes. For $r>r_0$, the intermolecular force is attractive.

Substituting the Lennard–Jones potential into these relations and using the expressions for $a$ and $b$ obtained in Eq.~(\ref{eq7}), one can obtain~\cite{BAV}
\be
\ba
d=(\frac{2\sqrt{6}Q}{3})^{\frac{1}{3}},\qquad u_0=\frac{27\sqrt{3}}{160\pi^2 Q}.
\ea
\ee

\subsection{Radial Distribution Functions of Coexisting Black Holes}

Having determined the parameters of the interaction potential, we now investigate the radial distribution functions of coexisting small and large charged AdS black holes. Below the critical point, the charged AdS black holes undergo a first-order phase transition between the small and large black hole phases. The corresponding coexistence curve can be determined
analytically by applying Maxwell's equal-area law in
the $T$--$S$ plane~\cite{PJ}. Specifically, at a
given pressure below the critical pressure, the
coexistence temperature can be obtained by solving
Maxwell's equal-area condition together with the
condition that the small and large black holes have
the same temperature. This yields the following
analytical expression for the coexistence curve~\cite{PJ}:
\be
\ba
\label{eq15}
\mathcal{T}^2=\frac{\mathcal{P}(3-\sqrt{\mathcal{P}})}{2},
\ea
\ee
where \(\mathcal{T}=T/T_c\) and \(\mathcal{P}=P/P_c\) denote the reduced temperature and pressure, respectively. For a given reduced temperature \(\mathcal{T}\), the corresponding reduced pressure \(\mathcal{P}\) can be determined from Eq.~(\ref{eq15}). Substituting these values into the equation of state~(\ref{eq5}), one can obtain three distinct solutions for the specific volume \(v\), corresponding to the small, intermediate, and large black hole branches. The corresponding molecular densities are then determined by \(\rho=1/v\). Among these three branches, the intermediate black hole is thermodynamically unstable, while the small and large black holes coexist with equal Gibbs free energy. The two coexisting phases have distinct molecular number densities, and thus the molecular number density undergoes a discontinuous jump across the first-order phase transition between small and large black holes.

\begin{figure}[t]
\includegraphics[width=0.8\textwidth]{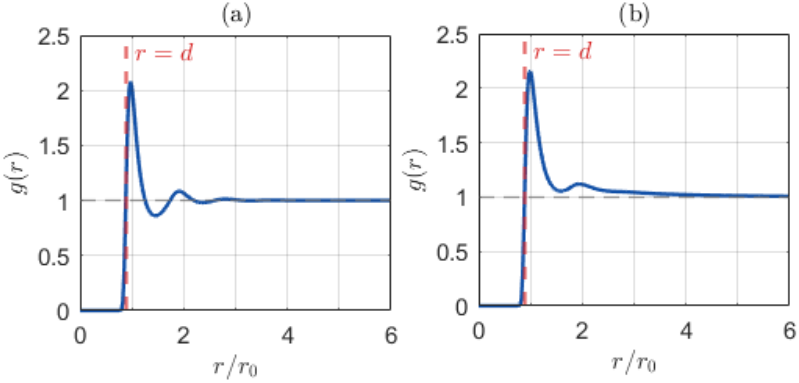}
\centering
\caption{(a) The radial distribution functions of the small black hole with molecular density $\rho=0.2997$. (b) The radial distribution functions of the large black hole with molecular density $\rho=0.1213$.}
\label{Fig2}
\end{figure}

In Fig.~\ref{Fig2}, we plot the radial distribution 
functions of the coexisting small and large charged 
AdS black holes at a reduced temperature of 
$\mathcal{T}=0.9$ along the phase coexistence curve. The corresponding reduced pressure is determined to be \(\mathcal{P}=0.7615\). From the equation of state, the molecular densities of the small and large black holes are obtained as \(\rho=0.2997\) and \(\rho=0.1213\), respectively. Using these molecular densities, the corresponding radial distribution functions can be obtained numerically by solving Eqs.~(\ref{eq10})--(\ref{eq12}). At short intermolecular distances, $g(r)$ approaches zero, indicating that the probability of finding another molecule near a reference molecule is strongly suppressed due to repulsive interactions. As the intermolecular distance increases, $g(r)$ gradually approaches unity, indicating that spatial correlations between molecules vanish at large separations. Furthermore, as shown in Figs.~\ref{Fig2}(a) and \ref{Fig2}(b), the two coexisting phases exhibit distinct radial distribution functions. Consequently, the first-order phase transition between the small and large black holes is accompanied by a discontinuous change in the radial distribution function.

\subsection{Density Fluctuations and the Phase Coexistence Curve}

\begin{figure}[t]
\includegraphics[width=0.5\textwidth]{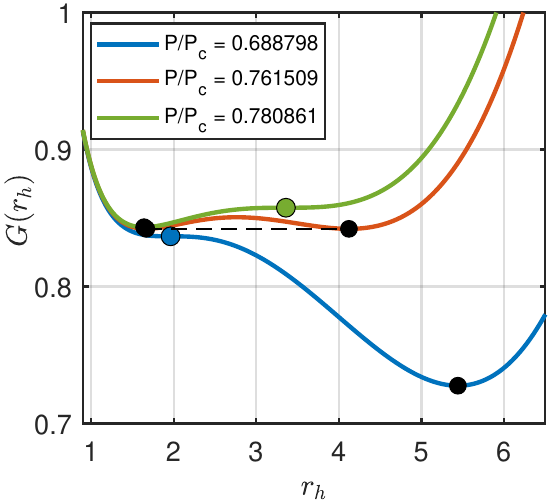}
\centering
\caption{Generalized free energy landscapes of charged AdS black holes at a fixed ensemble temperature $T_E=0.9T_c$ for three different pressures. The lower and upper spinodal pressures are $P=0.688798P_c$ and $P=0.780861P_c$, respectively, while the coexistence pressure is $P=0.761509P_c$. The blue and green markers indicate the corresponding spinodal points, where a local minimum merges with the intermediate maximum. The black markers denote the globally stable black hole states. At the coexistence pressure, the two minima have equal Gibbs free energies, corresponding to the coexistence of small and large black holes. The charge is fixed at $Q=1$.}
\label{Fig3}
\end{figure}

Before investigating the Nishikawa line in the supercritical 
region, we first examine the behavior of \(S(0)\) below the 
critical temperature, where small and large black holes can 
coexist along the phase coexistence curve. To better understand 
the phase structure and stability of these black hole states, 
we consider the generalized free energy landscape~\cite{AQO,AQP,AQQ,AQR,AQS,AQT,AQU,AQV,AQW,AQX,AQZ,BAA,BAB,BAC,BAD,BAE,BAF,BAG,BAH,BAI,BKKAJ}. 
The generalized free energy is applicable not only to on-shell 
black holes that satisfy the Einstein equations but also to 
off-shell black hole configurations with conical singularities. 
From a thermodynamic perspective, the generalized free energy 
can be obtained by replacing the Hawking temperature \(T\) 
in the on-shell free energy expression 
\(G_{\text{os}}=m-TS\) with the ensemble temperature 
\(T_{\text{E}}\), i.e.,
\be
\ba
G&=m-T_{\text{E}}S\\
&=\frac{r_h}{2}+\frac{r_h^3}{2l^2}+\frac{Q^2}{2r_h}
-T_{\text{E}}\pi r_h^2,
\ea
\ee
where \(m\) is the black hole mass and \(S=\pi r_h^2\) is the 
Bekenstein--Hawking entropy. By taking the derivative of 
\(G\) with respect to \(r_h\) and imposing the stationary 
condition \(\partial G/\partial r_h=0\), we obtain
\(T_{\text{E}}=1/(4\pi r_h)+3r_h/(4\pi l^2)
-Q^2/(4\pi r_h^3)\), which is identical to the expression for 
the Hawking temperature in Eq.~(\ref{eq4}). This indicates 
that the stationary points of the generalized free energy 
landscape correspond precisely to on-shell black hole states, 
whereas the remaining configurations correspond to off-shell 
states with $T_{\text{E}}\neq T$. As illustrated in Fig.~\ref{Fig3}, we plot the 
generalized free energy as a function of the horizon radius 
\(r_h\) at a fixed ensemble temperature but 
for different pressures. The local maxima correspond to 
thermodynamically unstable on-shell black hole states, 
whereas the local minima correspond to locally stable 
on-shell black hole states. The boundaries of the metastable 
region are determined by the spinodal conditions 
\(\partial G/\partial r_h=0\) and 
\(\partial^2 G/\partial r_h^2=0\). At a given temperature 
below the critical temperature, these conditions yield two 
spinodal pressures, corresponding to the merging of the 
intermediate unstable black hole branch with the small and 
large black hole branches, respectively.

Between the two spinodal pressures, the free energy landscape exhibits two local minima, corresponding to the stable small and large black hole phases, separated by an unstable intermediate state. At the coexistence pressure, the two minima have equal Gibbs free energies, indicating that the two phases can coexist in thermodynamic equilibrium. Since these phases possess different molecular number densities and radial distribution functions, their corresponding values of \(S(0)\) can also differ, reflecting distinct long-wavelength density fluctuations. Outside the interval bounded by the two spinodal pressures, only one locally stable black hole phase remains, characterized by a single molecular density, radial distribution function, and corresponding value of \(S(0)\).

\begin{figure}[t]
\includegraphics[width=0.5\textwidth]{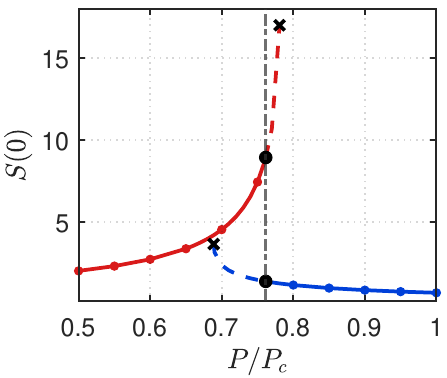}
\centering
\caption{The static structure factor $S(0)$ as a function of the reduced pressure $P/P_c$ at a fixed temperature $T=0.9T_c$. The red and blue curves correspond to the large and small black hole branches, respectively. Solid curves indicate globally stable states, while dashed curves indicate metastable states. Crosses mark the spinodal points, and the dash-dotted vertical line indicates the coexistence pressure. The black dots denote the coexisting small and large black hole states.}
\label{Fig4}
\end{figure}

In Fig.~\ref{Fig4}, we present the static structure factor $S(0)$ as a function of pressure at a fixed temperature $T=0.9T_c$. As shown in the figure, $S(0)$ increases monotonically with pressure along the large black hole branch, which terminates at the upper spinodal pressure. In contrast, along the small black hole branch, $S(0)$ decreases monotonically as the pressure increases from the lower spinodal pressure. However, to identify the phase boundary between small and large black holes, it is insufficient to consider the behavior of $S(0)$ along either branch separately. Instead, one must consider the globally stable phase. Just as a phase transition is determined by comparing the Gibbs free energies of different black hole branches rather than examining each branch separately, the behavior of $S(0)$ in the region between the two spinodal curves should also be examined along the globally stable branches. While $S(0)$ along an individual branch characterizes the density fluctuations of that particular black hole state, only its behavior along the globally stable branches reflects the overall structural behavior of the system as pressure varies. Based on this consideration, we examine $S(0)$ along the globally stable black hole branches. Our numerical results show that, although $S(0)$ varies monotonically along each individual branch, its maximum along the globally stable branches occurs at the coexistence pressure, where the first-order phase transition between small and large black holes takes place.

\begin{figure}[t]
\includegraphics[width=0.96\textwidth]{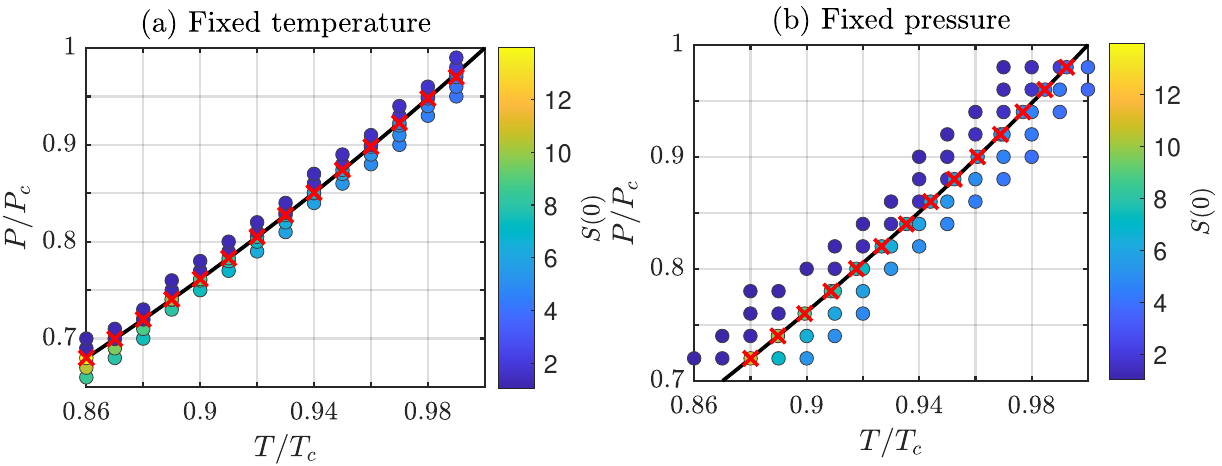}
\centering
\caption{The zero wave number static structure factor \(S(0)\) as a function of pressure at different fixed temperatures and as a function of temperature at different fixed pressures in the reduced temperature and pressure plane. The colored dots represent the values of \(S(0)\), with the color scale indicating their magnitudes. The red crosses mark the thermodynamic states at which \(S(0)\) reaches its maximum for each fixed temperature or fixed pressure, while the black solid line represents the theoretical phase coexistence curve given by Eq.~(\ref{eq15}).}
\label{Fig5}
\end{figure}

To further investigate this property, we extend our analysis to different temperatures below the critical temperature. At each fixed temperature, we determine the maximum of $S(0)$ along the globally stable black hole branches as the pressure varies. The results are shown in Fig.~\ref{Fig5} (a). We then compare the locus of these maxima with the theoretical phase coexistence curve given by Eq.~(\ref{eq15}) and find that they are in good agreement. Alternatively, we consider a different thermodynamic path by fixing the pressure and varying the temperature, with the corresponding results presented in Fig.~\ref{Fig5} (b). Together with the results obtained by varying the pressure at fixed temperatures, this demonstrates that, below the critical point, the maxima of $S(0)$ consistently identify the phase coexistence boundary, regardless of whether the temperature or pressure is varied. These findings indicate that the zero wave number static structure factor provides a consistent characterization of the phase boundary between small and large black holes in the subcritical regime.

\begin{figure}[t]
\includegraphics[width=0.96\textwidth]{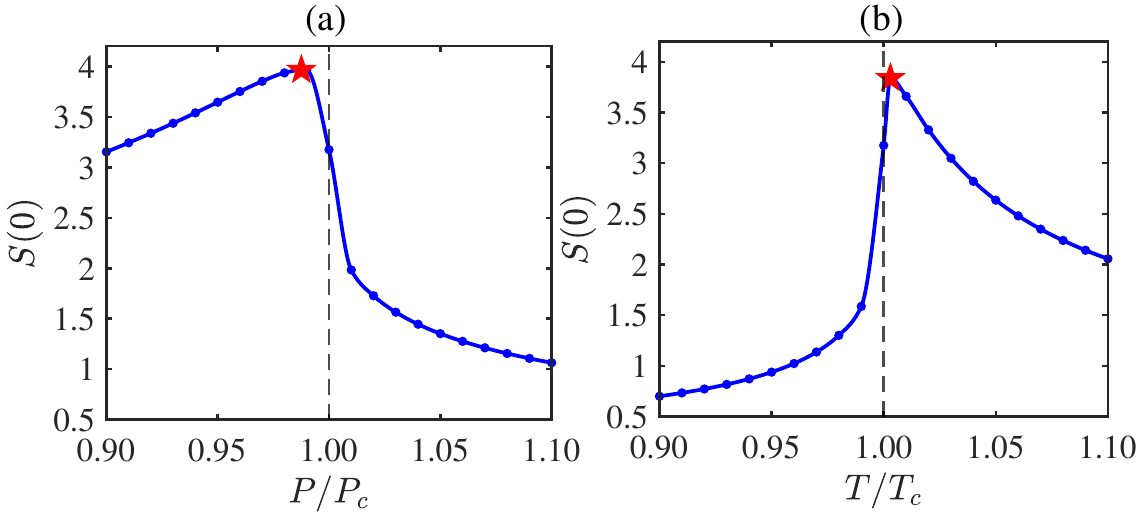}
\centering
\caption{(a) The static structure factor at zero wave number, \(S(0)\), as a function of pressure along the critical isotherm. (b) The static structure factor at zero wave number, \(S(0)\), as a function of temperature along the critical isobar. The red stars indicate the pressure and temperature at which \(S(0)\) reaches its maximum along the critical isotherm and critical isobar, respectively.}
\label{Fig6}
\end{figure}

 \subsection{Nishikawa Lines along Isothermal and Isobaric Paths}

Having established that the maxima of $S(0)$ reproduce the phase coexistence curve below the critical point, we now extend our investigation beyond the subcritical regime to examine the Nishikawa lines along different thermodynamic paths. As the system approaches the critical point, the two spinodal curves converge and eventually meet at the critical point, where the small and large black hole branches merge into a single branch. Since the two spinodal curves lie below the critical temperature and pressure, neither the critical isotherm ($T=T_c$) nor the critical isobar ($P=P_c$) passes through the region of multiple black hole branches. Therefore, whether the system is examined along the critical isotherm with varying pressure or along the critical isobar with varying temperature, each thermodynamic state is characterized by a unique molecular number density, a corresponding radial distribution function $g(r)$, and a single value of the static structure factor $S(0)$. In Fig.~\ref{Fig6}, we further examine the behavior of $S(0)$ as the system approaches the critical point along these two thermodynamic paths. It can be seen that the maxima of \(S(0)\) along both the critical isotherm and the critical isobar are located very close to, but do not exactly coincide with, the critical point.

\begin{figure}[t]
\includegraphics[width=0.96\textwidth]{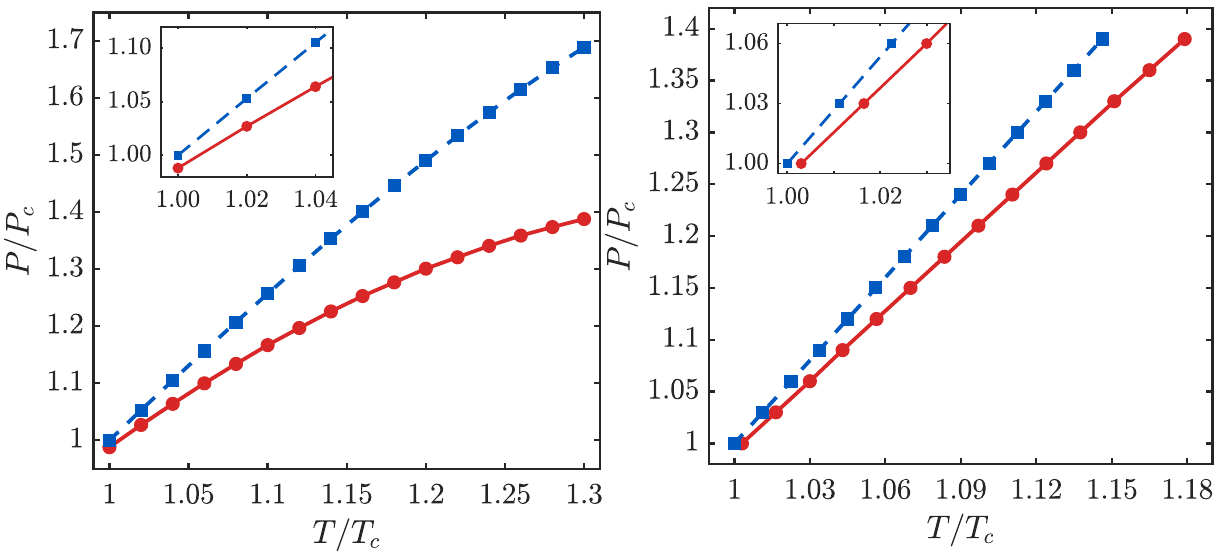}
\centering
\caption{Comparison between the Nishikawa lines determined 
from the local maxima of the zero wave number static 
structure factor $S(0)$ (red solid lines with circles) 
and the Widom lines determined from the local maxima 
of the isothermal compressibility $\kappa_T$ (blue 
dashed lines with squares) in the reduced 
temperature--pressure plane. The local maxima are 
obtained by varying pressure at fixed temperature 
in (a) and varying temperature at fixed pressure 
in (b). The insets show enlarged views of the 
vicinity of the critical point, highlighting that 
the Widom lines originate from the critical point, 
whereas the corresponding Nishikawa lines do not.}
\label{Fig7}
\end{figure}

We further extend our analysis to the supercritical region, where no discontinuous phase transition occurs due to its single-phase nature. In Fig.~\ref{Fig7}, we examine the local maxima of $S(0)$ along both isothermal and isobaric paths. It should be noted that the locations of the local maxima generally depend on the choice of thermodynamic paths. Consequently, the crossover lines determined along different thermodynamic paths do not necessarily coincide with each other. On the other hand, from a macroscopic thermodynamic perspective, the Widom line is commonly used to distinguish small-black-hole-like and large-black-hole-like behavior in the supercritical region. To facilitate a direct comparison with the Nishikawa lines, we determine the Widom lines from the local maxima of the isothermal compressibility $\kappa_T$ along the same thermodynamic paths. Using the relation $V=\pi v^3/6$ and the equation of state~(\ref{eq5}), the isothermal compressibility can be expressed as
\begin{equation}
\kappa_T\equiv-\frac{1}{V}
\left(\frac{\partial V}{\partial P}\right)_T
=\frac{3\pi v^4}{\pi T v^3-v^2+8Q^2}.
\end{equation}
As can be seen from Fig.~\ref{Fig7}, the Widom lines determined from the local maxima of the isothermal compressibility along both isothermal and isobaric paths originate from the critical point and extend into the supercritical region. In contrast, the corresponding loci of local maxima of $S(0)$ do not originate precisely from the critical point, consistent with the observations in Fig.~\ref{Fig6}. Furthermore, although the two different criteria yield qualitatively similar crossover behavior, the deviations between the corresponding lines become increasingly pronounced as the system moves away from the critical point. These deviations are particularly evident along the isothermal paths in Fig.~\ref{Fig7}(a).

\subsection{Density Fluctuations along Paths Parallel to the Critical Isochore}

It should be emphasized that, although different criteria for characterizing the supercritical crossover do not necessarily yield identical crossover lines far from the critical point, their behavior in the vicinity of the critical point is of particular importance because of its relevance to critical scaling laws. In addition to the isothermal and isobaric paths considered above, another important class of thermodynamic paths consists of those parallel to the critical isochore.  In Ref.~\cite{BAM}, the authors identified two supercritical crossover lines, denoted by $L^{+}$ and $L^{-}$, by locating the local maxima of the isothermal compressibility along such paths on either side of the critical isochore. These two crossover lines divide the phase diagram above the critical temperature into three distinct regions: the small black hole region, the large black hole region, and the supercritical black hole region where small and large black holes are indistinguishable. Interestingly, these two crossover lines obey universal scaling laws near the critical point, which establishes a connection between supercritical crossover behavior and the critical properties of the system. Specifically, each thermodynamic path is characterized by a fixed pressure deviation from the critical isochore, defined as $\delta P=P(v,T)-P(v_c,T)$, where $P(v_c,T)$ denotes the pressure along the critical isochore. Near the critical point, the two crossover lines satisfy the scaling laws
\be
\ba
\label{eq57}
|\delta P^{\pm}|\propto (T-T_c)^{1.5}, 
\ea
\ee
where $1.5$ is the critical exponent of charged AdS black holes. 

\begin{figure}[t]
\includegraphics[width=0.96\textwidth]{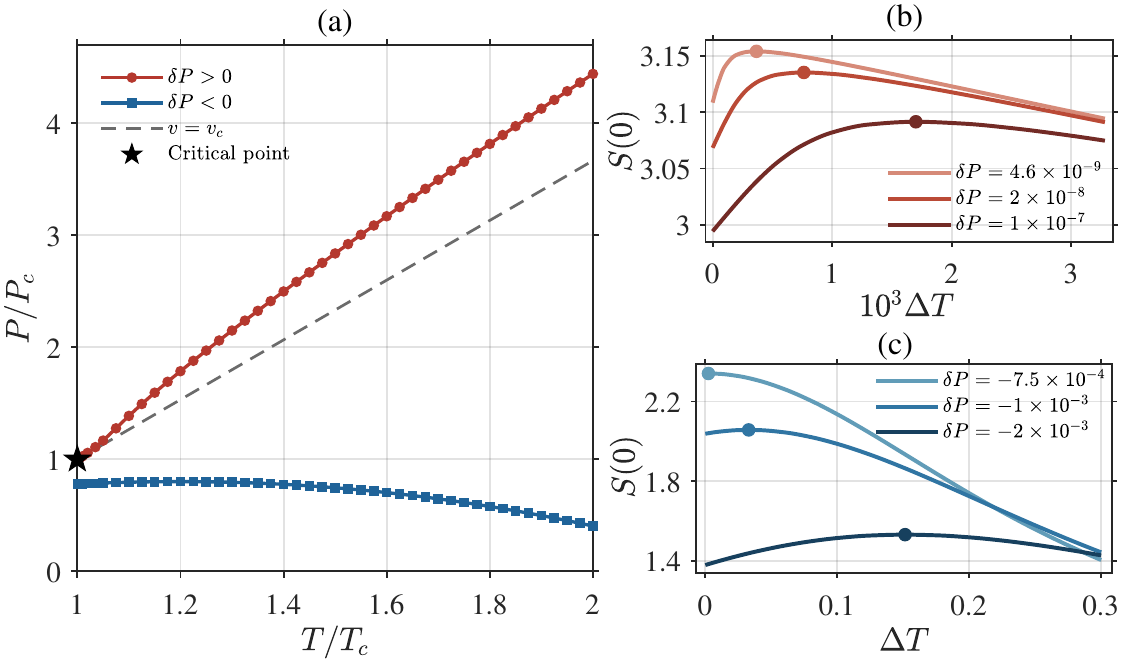}
\centering
\caption{Local maxima of the zero wave number static structure factor $S(0)$ along thermodynamic paths parallel to the critical isochore. (a) Loci of the local maxima of $S(0)$ in the reduced temperature--pressure plane. The red and blue curves correspond to positive and negative values of $\delta P$, respectively. The dashed line represents the critical isochore ($v=v_c$), and the black star denotes the critical point. (b) and (c) Variations of $S(0)$ with temperature along representative paths with fixed positive and negative values of $\delta P$, respectively. The dots in panels (b) and (c) indicate the corresponding local maxima of $S(0)$.}
\label{Fig8}
\end{figure}

Motivated by these findings, we further investigate the local maxima of $S(0)$ along the same thermodynamic paths. In Figs.~\ref{Fig8}(b) and \ref{Fig8}(c), we plot the variation of $S(0)$ with temperature along several representative thermodynamic paths characterized by positive and negative values of $\delta P$, respectively. Since $\delta P$ is held fixed along each path, these paths are parallel to the critical isochore in the $P$--$T$ plane. By identifying the local maximum of $S(0)$ along each path and determining its corresponding temperature and pressure, we obtain two distinct loci of local maxima on either side of the critical isochore, as shown in Fig.~\ref{Fig8}(a). Each point on these two loci therefore corresponds to a local maximum of $S(0)$ along a thermodynamic path with a specific value of $\delta P$.

As can be seen from Fig.~\ref{Fig8}(a), the two loci exhibit markedly different behavior in the vicinity of the critical point. While the locus associated with positive $\delta P$ (red line) passes close to the critical point, the locus associated with negative $\delta P$ (blue line) remains
well separated from it. Moreover, the latter lies entirely outside the supercritical region ($\Delta T>0$ and $\Delta P>0$), falling within the regime characterized by $\Delta T>0$ and $\Delta P<0$, where $\Delta T=T-T_c$ and $\Delta P=P-P_c$. This behavior differs significantly from that of the $L^{+}$ and $L^{-}$ lines determined from the local maxima of the isothermal compressibility, both of which originate from the critical point
and initially extend into the supercritical region (see Fig.~\ref{Fig12}). More importantly, the finite pressure offset $\delta P$ at $\Delta T=0$ prevents the negative-$\delta P$ branch from exhibiting the expected critical scaling behavior described by Eq.~(\ref{eq57}). These observations further suggest that the previously proposed effective interaction potential may not adequately capture the microscopic density fluctuations associated with the critical behavior of charged AdS black holes. It is therefore necessary to reconsider the determination of the interaction potential parameters by explicitly incorporating the critical properties of the black hole system.

\section{The Modified Interaction Potential Based on Critical Properties}
\label{TMIPBOCP}

In this section, we retain the functional form of the Lennard--Jones potential given by Eq.~(\ref{eq6}) but redetermine its parameters by requiring that $S(0)$ reach a local maximum at the critical point along both the critical isotherm and the critical isobar. Using the modified interaction potential, we then calculate $S(0)$ and investigate the resulting
Nishikawa lines along different thermodynamic paths, with particular attention to their near-critical scaling behavior.

\subsection{Determination of the Modified Interaction Potential}

In the previously proposed interaction potential, the parameter $d$ is determined through the relation $b=d^3$ in Eq.~(\ref{eq52}). However, there is an additional freedom in relating the volume parameter $b$ to the length parameter $d$, since the relation between them is not uniquely determined. 

To illustrate this point, we consider characteristic spheres of diameter $d$. Different spatial arrangements of these characteristic spheres lead to different relations between $b$ and $d$. Such arrangements can be described by the occupancy fraction $\eta$, defined as the ratio of the volume of the characteristic sphere to the effective volume $b$ associated with each molecule, namely,
\be
\ba
\label{eq61}
\eta=\frac{4\pi}{3b}\left(\frac{d}{2}\right)^3
=\frac{\pi d^3}{6b}.
\ea
\ee
It can be seen that the relation $b=d^3$ adopted in the previous work corresponds to a particular choice of the occupancy fraction, namely, $\eta=\pi/6$. More generally, different choices of $\eta$ yield different values of $d$ for a given $b$, according to 
$d=\left({6\eta b}/{\pi}\right)^{1/3}$. Other choices of the occupancy fraction have also 
been considered in the literature. For example, Ref.~\cite{BAY} considers the closest packing of the characteristic spheres, which corresponds to an occupancy fraction of $\eta=\sqrt{2}\pi/6$, while Ref.~\cite{BAX} directly identifies the volume parameter 
$b$ with the volume of a characteristic sphere, corresponding to $\eta=1$. 

\begin{figure}[t]
\includegraphics[width=0.96\textwidth]{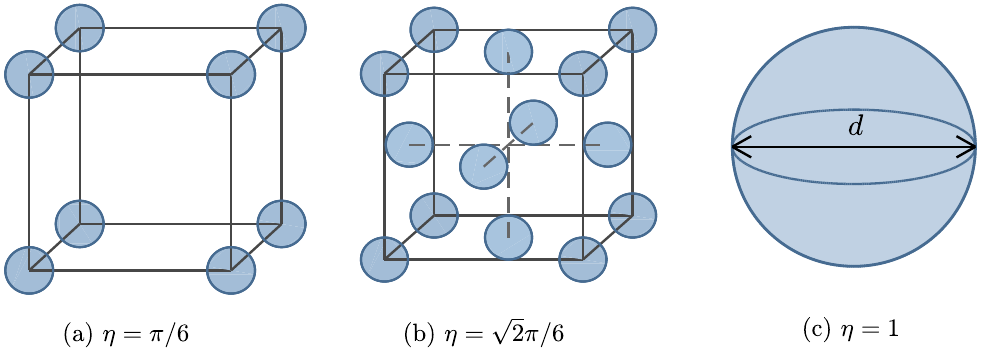}
\centering
\caption{Schematic illustrations of three geometric prescriptions for relating the effective molecular volume \(b\) to the characteristic diameter \(d\). (a) Simple cubic arrangement, corresponding to an effective occupancy fraction \(\eta=\pi/6\). (b) Face-centered cubic arrangement with closest packing, corresponding to \(\eta=\sqrt{2}\pi/6\). (c) The volume of a characteristic sphere is directly identified with the effective molecular volume \(b\), corresponding to \(\eta=1\). Here, \(d\) denotes the diameter of the characteristic spheres.}
\label{Fig9}
\end{figure}

The geometric configurations corresponding to these three choices are illustrated in Fig.~\ref{Fig9}. For the simple cubic arrangement shown in Fig.~\ref{Fig9}(a), each of the eight vertices of the cube is occupied by a characteristic sphere, with one eighth of each sphere lying within the cube. Therefore, the side length of the cube is equal to the diameter $d$ of a characteristic sphere and the occupancy fraction is given by $\eta={8\times\frac{1}{8}\times\frac{4\pi}{3}\left(\frac{d}{2}\right)^3}/{d^3}=\frac{\pi}{6}$. For the face-centered cubic arrangement, which is one of the closest-packing configurations of identical spheres, as shown in Fig.~\ref{Fig9}(b), characteristic spheres are located at the eight vertices and the centers of the six faces of the cube. Since adjacent spheres touch each other along the face diagonals, the side length of the cube is $\sqrt{2}d$. Each sphere at a vertex contributes one eighth of its volume to the cube, while each sphere at a face center contributes one half of its volume. Therefore, the occupancy fraction is given by $\eta={\left(8\times\frac{1}{8}+6\times\frac{1}{2}\right)\times\frac{4\pi}{3}\left(\frac{d}{2}\right)^3}/{\left(\sqrt{2}d\right)^3}=\frac{\sqrt{2}\pi}{6}$. Finally, for the geometric prescription shown in Fig.~\ref{Fig9}(c), the volume parameter $b$ is directly identified with the volume of a characteristic sphere, without accounting for any interstitial volume. The corresponding occupancy fraction is thus $\eta={\frac{4\pi}{3}\left(\frac{d}{2}\right)^3}/{\frac{4\pi}{3}\left(\frac{d}{2}\right)^3}=1$.

Rather than fixing the occupancy fraction a priori, we treat it as an adjustable parameter to be determined by the critical properties of charged AdS black holes. Meanwhile, we require that the constraint derived from the mean-field approximation, $a=-2\pi\int_{r_0}^{\infty}u(r)r^2dr$ in Eq.~(\ref{eq52}), with $r_0=2^{1/6}d$, remains unchanged. For a given value of $\eta$, the parameter $d$ is determined from Eq.~(\ref{eq61}), while the interaction strength $u_0$ is subsequently determined from the above mean-field constraint. Our objective is therefore to identify a particular value of the occupancy fraction $\eta$ such that the resulting static structure factor $S(0)$ 
reaches a local maximum precisely at the critical point along both the critical isotherm and the critical isobar. It is worth noting that, in the present analysis, the occupancy fraction $\eta$ is not necessarily restricted to the conventional range between zero and one. Unlike hard-sphere interactions, for which the diameter defines an impenetrable boundary, the Lennard--Jones potential exhibits a finite repulsive force at $r=d$. Consequently, intermolecular separations smaller than $d$ 
are not strictly forbidden, and the characteristic spheres 
may effectively overlap. This feature can also be observed 
in Fig.~\ref{Fig2}, where the radial distribution function 
$g(r)$ obtained using the simple-cubic prescription 
($\eta=\pi/6$) takes nonzero values at certain separations 
smaller than $d$, indicating a nonzero probability of 
finding another molecule within a distance $d$ of a 
reference molecule.  In this sense, $\eta$ should be understood as an effective geometric parameter rather than a strict packing fraction of nonoverlapping hard spheres.

Although the occupancy fraction $\eta$ is the only adjustable parameter, we actually impose two requirements, namely, that $S(0)$ reaches a local maximum at the critical point along both the critical isotherm and the critical isobar. Remarkably, we find that a single value of $\eta$ can simultaneously satisfy both requirements. This may be attributed to the fact that the thermodynamic behavior along these two paths is governed by the same underlying critical scaling properties, suggesting that the two requirements may not be independent of each other. Specifically, we obtain $d=1.935925$. The corresponding occupancy fraction is determined to be $\eta=2.326376$ from Eq.~(\ref{eq61}), while the interaction strength is obtained as $u_0=0.006665$ using the mean-field constraint in Eq.~(\ref{eq52}). The fact that $\eta>1$ implies that the volume of a characteristic sphere exceeds the effective volume $b$. Within the geometric picture introduced above, this corresponds to an effective overlap of the characteristic spheres when each molecule is assigned a volume $b$. Such an
overlap is permissible within the Lennard--Jones
description, since the characteristic diameter $d$
does not represent an impenetrable hard-core diameter.
Furthermore, it should be emphasized that the effective
volume parameter $b$ differs from the specific volume
$v$ of the system. In particular, at the critical point,
where $v_c=3b$, the occupancy fraction defined in terms
of $v_c$ is given by
$\pi d^3/(6v_c)=0.775459$. Beyond this phenomenological geometric interpretation,
the microscopic interactions between black hole molecules
are fully characterized within our model by the Lennard--Jones potential with the above parameters
$u_0$ and $d$, without the need for an explicit
treatment of the overlap of characteristic spheres.

\begin{figure}[t]
\includegraphics[width=0.96\textwidth]{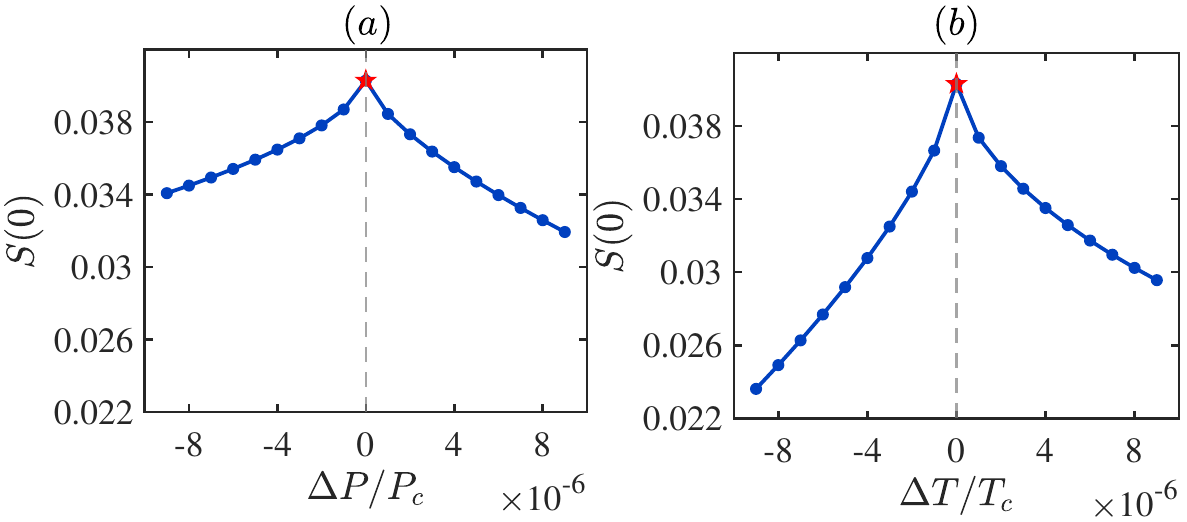}
\centering
\caption{Variations of the zero-wave-number static structure factor \(S(0)\) near the critical point for the modified Lennard–Jones interaction potential. (a) \(S(0)\) as a function of the reduced pressure deviation \(\Delta P/P_c=(P-P_c)/P_c\) along the critical isotherm \(T=T_c\). (b) \(S(0)\) as a function of the reduced temperature deviation \(\Delta T/T_c=(T-T_c)/T_c\) along the critical isobar \(P=P_c\). The red stars mark the critical point, where \(S(0)\) reaches a local maximum along both thermodynamic paths.}
\label{Fig10}
\end{figure}

Using the modified interaction potential with the above parameters, we calculate the variation of $S(0)$ along both the critical isotherm and the critical isobar, with the corresponding results presented in Fig.~\ref{Fig10}. As can be seen from Fig.~\ref{Fig10}(a), along the critical isotherm, $S(0)$ increases with pressure for $P<P_c$, reaches a maximum at $P=P_c$, and subsequently decreases for $P>P_c$. Similarly, along the critical isobar shown in Fig.~\ref{Fig10}(b), $S(0)$ increases with temperature for $T<T_c$, reaches a maximum at $T=T_c$, and decreases for $T>T_c$. In contrast to the results obtained using the previously proposed interaction potential in Fig.~\ref{Fig6}, the maxima of $S(0)$ along both thermodynamic paths now coincide with the critical point. These results demonstrate that adjusting the effective occupancy fraction, without changing the functional form of the Lennard--Jones potential or the mean-field constraint, enables the modified interaction potential to reproduce the location of the maximum of density fluctuations at the critical point.

\subsection{Radial Distribution Functions near the Critical Point}

\begin{figure}[t]
\includegraphics[width=0.96\textwidth]{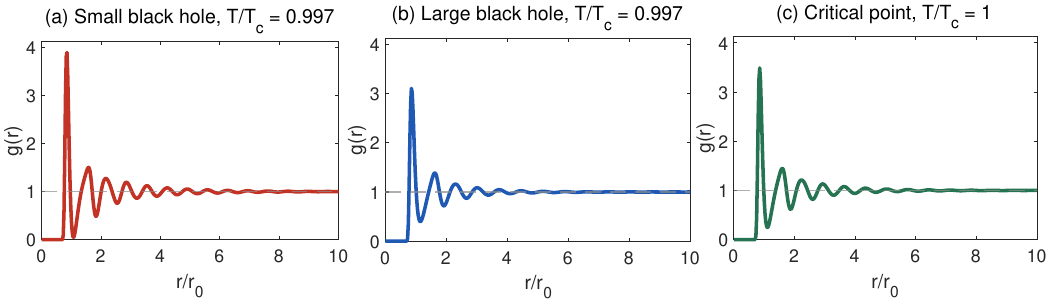}
\centering
\caption{Radial distribution functions \(g(r)\) of charged AdS black hole molecules calculated using the modified Lennard–Jones interaction potential. (a) Small black hole and (b) large black hole on the coexistence curve at \(T=0.997T_c\). (c) Radial distribution function at the critical point \((T_c,P_c)\). The small black hole exhibits a higher first peak and more persistent oscillations than the large black hole, indicating stronger spatial correlations. As the critical point is approached along the coexistence curve, the radial distribution functions of the two phases gradually merge into a single curve.}
\label{Fig11}
\end{figure}

Using the modified interaction potential, we further investigate the radial distribution functions in the vicinity of the critical point. Specifically, Figs.~\ref{Fig11}(a) and (b) show the radial distribution functions of the coexisting small and large black holes at $T=0.997T_c$, respectively. Since the temperature is below the critical temperature, the two coexisting phases are characterized by distinct molecular number densities and thus different radial distribution functions. Consequently, when the system crosses the phase coexistence curve, the first-order phase transition is accompanied by a discontinuous change in the radial distribution function. Furthermore, compared with the large black hole, the radial distribution function of the small black hole exhibits a higher first peak and more persistent oscillations extending to larger intermolecular separations. These features indicate stronger spatial correlations among black hole molecules, suggesting a more pronounced liquid-like structure in the small black hole. These features are consistent with the macroscopic thermodynamic picture inferred from the $P$-$V$ diagram derived from the equation of state, in which small and large black holes correspond to the liquid and gas phases of a van der Waals fluid, respectively. As the system approaches the critical point along the phase coexistence curve, the difference between the molecular number densities of the two phases gradually vanishes. At the critical point, the two phases become indistinguishable, and their radial distribution functions merge into a single one, as shown in Fig.~\ref{Fig11}(c). This behavior reflects the disappearance of the structural distinction between small and large black holes at the critical point from a microscopic perspective.

\subsection{Nishikawa Lines and Other Supercritical Crossover Lines}

\begin{figure}[t]
\includegraphics[width=0.96\textwidth]{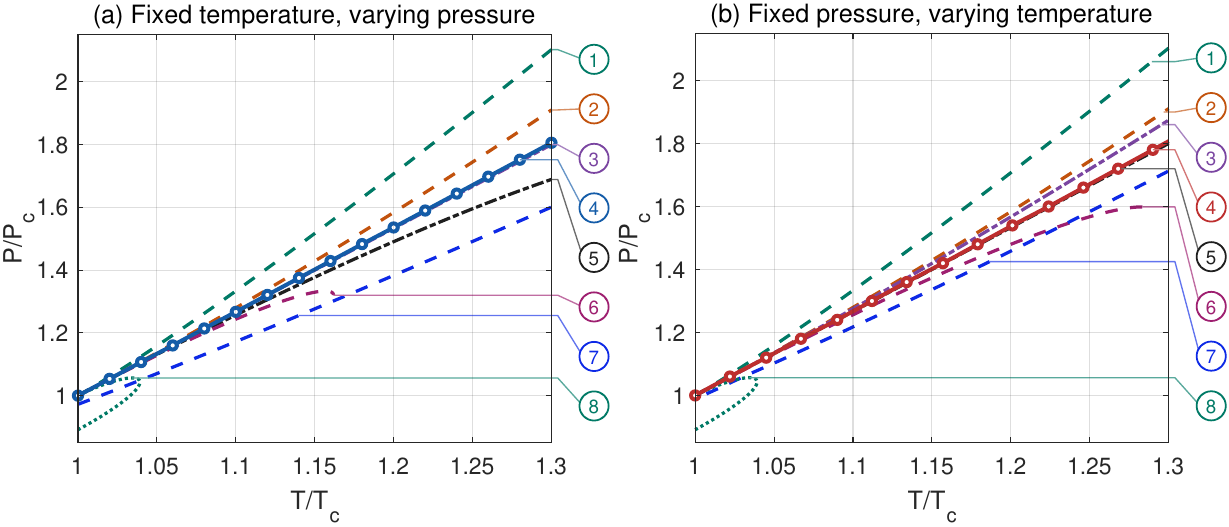}
\centering
\caption{Supercritical crossover lines for charged AdS black holes in the reduced $(T/T_c,P/P_c)$ plane. The Nishikawa line \mbox{\textcircled{\scriptsize 4}} (solid line with open circles) traces local maxima of $S(0)$ calculated with the modified interaction potential. Each open circle marks a maximum found by varying pressure at fixed temperature in (a) or temperature at fixed pressure in (b). The other curves represent the $L^+$ and $L^-$ lines (\mbox{\textcircled{\scriptsize 1}} and \mbox{\textcircled{\scriptsize 8}}, respectively)~\cite{BAM}; the Widom lines determined from Lee--Yang zeros (\mbox{\textcircled{\scriptsize 2}})~\cite{BAK}, the maxima of the scaled variance (\mbox{\textcircled{\scriptsize 3}})~\cite{BAJ}, the maxima of the isothermal compressibility $\kappa_T$ (\mbox{\textcircled{\scriptsize 5}}), and the maxima of the isobaric heat capacity (\mbox{\textcircled{\scriptsize 6}}); and the kinetic crossover line determined from the autocorrelation time (\mbox{\textcircled{\scriptsize 7}})~\cite{BAL}. Except for the kinetic crossover line (\mbox{\textcircled{\scriptsize 7}}), all crossover lines originate from the critical point.}
\label{Fig12}
\end{figure}

It is then natural to extend our investigation to the supercritical region. Although the discontinuous change in the radial distribution function disappears beyond the critical point due to the single-phase nature of the supercritical region, the local maxima of $S(0)$ can still be used to characterize the continuous crossover between small-black-hole-like and large-black-hole-like behavior. Following the same procedure as in Sec.~\ref{TPPIPO}, we determine the local maxima of $S(0)$ by varying pressure at fixed temperatures and by varying temperature at fixed pressures, with the corresponding results presented in Figs.~\ref{Fig12}(a) and~\ref{Fig12}(b), respectively.

In contrast to the results obtained using the previously proposed interaction potential, both Nishikawa lines obtained using the modified interaction potential originate from the critical point and extend into the supercritical region. Interestingly, the two Nishikawa lines obtained along isothermal and isobaric paths nearly coincide throughout the temperature range investigated. Although a slight deviation can be observed as the system moves away from the critical point, both paths yield remarkably similar locations of the supercritical crossover. Such close agreement, however, does not necessarily extend to other thermodynamic paths, as will be demonstrated in the following subsection for paths parallel to the critical isochore. For comparison, we also present in Fig.~\ref{Fig12} several supercritical crossover lines previously identified from different perspectives, including those determined from the maxima of the scaled variance~\cite{BAJ}, the isothermal compressibility, and the isobaric heat capacity, as well as the kinetic crossover line determined from the autocorrelation time~\cite{BAL}, the crossover line derived from the Lee--Yang zeros~\cite{BAK}, and the recently proposed $L^+$ and $L^-$ lines~\cite{BAM}. As shown in Fig.~\ref{Fig12}, the Nishikawa lines exhibit good agreement with the Widom lines obtained from macroscopic thermodynamic quantities. This agreement is particularly evident along isobaric paths, where the temperature is varied at fixed pressure, for which the Nishikawa line closely follows the Widom line determined by the maxima of the isothermal compressibility. Considering that the former is obtained from the microscopic interactions between black hole molecules, whereas the latter is determined directly from the macroscopic equation of state, such agreement provides further support for the modified interaction potential in describing the supercritical crossover behavior of charged AdS black holes.

\subsection{Nishikawa Lines along Paths Parallel to the Critical Isochore}

Having examined the Nishikawa lines along isothermal and isobaric paths, we now turn to the thermodynamic paths parallel to the critical isochore, for which the supercritical crossover lines determined from the isothermal compressibility exhibit universal scaling behavior near the critical point~\cite{BAM}. An important question is whether such scaling behavior can also be recovered from the microscopic density fluctuations of black hole molecules using the modified interaction potential.

\begin{figure}[t]
\includegraphics[width=0.96\textwidth]{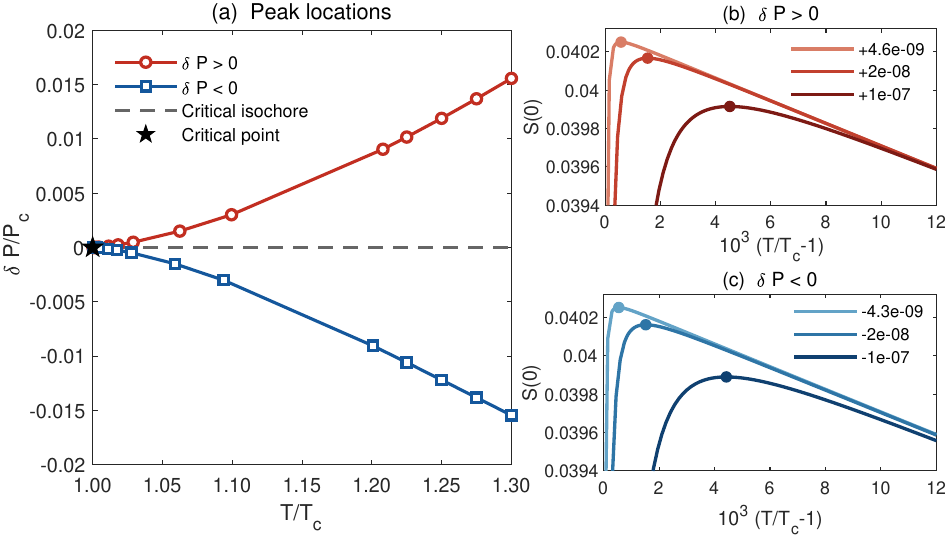}
\centering
\caption{Loci of local maxima of the zero-wave-number structure factor $S(0)$ for the modified interaction potential along paths parallel to the critical isochore. (a) Each point gives the peak temperature and the fixed pressure offset of the corresponding path. The black star marks the critical point. (b,c) Variation of $S(0)$ with reduced temperature $\Delta T/T_c=(T-T_c)/T_c$ along representative paths with fixed positive and negative $\delta P$, respectively. Each filled dot marks a local maximum whose position contributes one point to the corresponding branch in (a).}
\label{Fig13}
\end{figure}

Following the procedure introduced in Sec.~\ref{TPPIPO}, we consider a series of thermodynamic paths characterized by a fixed pressure deviation $\delta P=P(v,T)-P(v_c,T)$ from the critical isochore. For each path, we determine the temperature at which $S(0)$ reaches a local maximum. The variations of $S(0)$ along several representative paths with positive 
and negative values of $\delta P$ are shown in Figs.~\ref{Fig13}(b) and~\ref{Fig13}(c), respectively. The corresponding loci of local maxima on both sides of the critical isochore are presented in Fig.~\ref{Fig13}(a).

Compared with the results obtained using the previously proposed interaction potential in Fig.~\ref{Fig8}, two notable differences can be observed. First, both crossover lines obtained using the modified interaction potential originate from the critical point, irrespective of whether $\delta P$ is positive or negative. Second, both crossover lines remain within the supercritical region characterized by $\Delta T>0$ and $\Delta P>0$ over the entire temperature range considered here. To clarify the latter point, we note that
$\delta P/P_c=P/P_c-P(v_c,T)/P_c$ measures the signed
vertical distance in reduced pressure from the critical
isochore at a given temperature $T$. Accordingly, the red
and blue branches in Fig.~\ref{Fig13}(a) lie above and below the critical
isochore, respectively. In these coordinates, the critical
isochore corresponds to the horizontal line $\delta P=0$,
whereas the critical isobar $P=P_c$ is given by
$\delta P/P_c=-(8/3)(T/T_c-1)$, yielding
$\delta P/P_c=-0.80$ at $T/T_c=1.30$. Both branches
lie above the critical isobar throughout the plotted
range $1<T/T_c\leq1.30$, confirming that they remain
within the supercritical region. This feature also distinguishes the crossover line associated with negative $\delta P$ from the compressibility-based $L^-$ line, which bends into the region characterized by $\Delta T>0$ and $\Delta P<0$ as the system moves away from the critical point. Furthermore, the two crossover lines exhibit an approximately symmetric behavior with respect to the critical isochore in the vicinity of the critical point. This observation motivates us to further examine whether the two crossover lines obey the same scaling law near the critical point.

\subsection{Near-Critical Scaling Behavior of the Nishikawa Lines}

To further characterize the behavior of the two crossover lines in the vicinity of the critical point, we investigate the scaling relation between the pressure deviation from the critical isochore and the temperature deviation from the critical temperature. Specifically, we consider the following scaling form:
\be
\ba
    \frac{|\delta P|}{P_c}
    \sim \alpha
    \left(\frac{T}{T_c}-1\right)^{\beta},
\ea
\ee
where $\alpha$ and $\beta$ denote the prefactor and the scaling exponent, respectively.

\begin{figure}[t]
\includegraphics[width=0.96\textwidth]{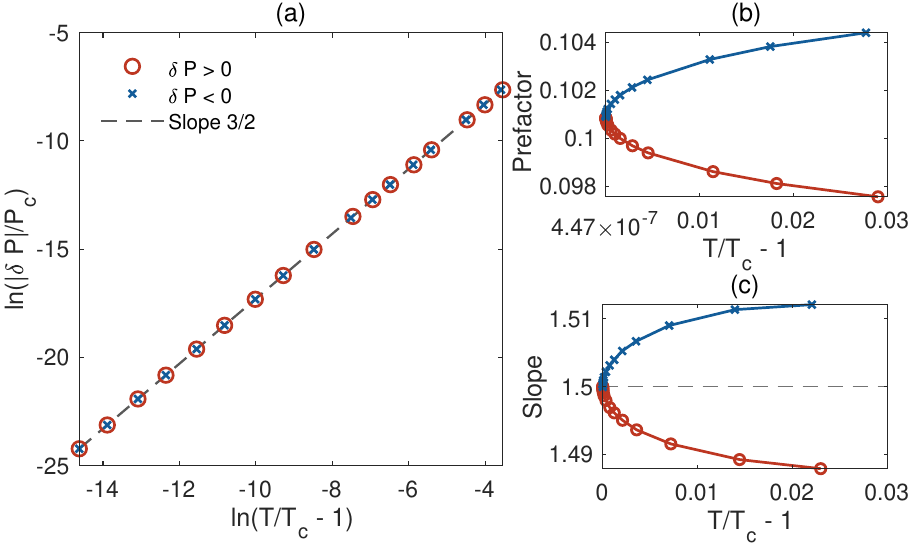}
\centering
\caption{Near-critical scaling of the two loci of local maxima of $S(0)$
shown in Fig.~\ref{Fig13}(a) for the modified interaction potential. Each point
corresponds to the temperature $T$ at which $S(0)$ reaches a local
maximum along a path of fixed pressure offset
$\delta P=P-P(v_c,T)$ from the critical isochore. Red and blue denote
$\delta P>0$ and $\delta P<0$, respectively.
(a) $\ln(|\delta P|/P_c)$ versus $\ln(T/T_c-1)$ for the two branches.
The dashed line has slope $3/2$.
(b) The prefactor $(|\delta P|/P_c)/(T/T_c-1)^{3/2}$ approaches
approximately $0.101$ on both branches as $T$ approaches $T_c$ from above.
(c) The local logarithmic slope
$\Delta\ln(|\delta P|/P_c)/\Delta\ln(T/T_c-1)$ is evaluated between
successive points on each branch. Both slopes approach $3/2$
(horizontal dashed line), consistent with the near-critical scaling
$|\delta P|/P_c\propto(T/T_c-1)^{3/2}$.}
\label{Fig14}
\end{figure}

In Fig.~\ref{Fig14}(a), we plot $\ln(|\delta P|/P_c)$ as a function of $\ln(T/T_c-1)$ for the two crossover lines. It can be seen that the numerical results for both crossover lines are well described by a linear relation with a slope of $3/2$ in the vicinity of the critical point. To further examine this scaling behavior, we calculate the corresponding prefactor and the local scaling exponent according to
\be
\ba
\alpha=\frac{|\delta P|/P_c}{(T/T_c-1)^{3/2}}
\ea
\ee
and
\be
\ba
\beta=\frac{\Delta\ln(|\delta P|/P_c)}{\Delta\ln(T/T_c-1)},
\ea
\ee
respectively, where the local scaling exponent $\beta$ is evaluated between successive numerical points along each crossover line. The corresponding results are presented in Figs.~\ref{Fig14}(b) and~\ref{Fig14}(c).

Remarkably, as the system approaches the critical point, the prefactors associated with the two crossover lines approach the same value of approximately $0.101$, while the corresponding local scaling exponents approach $3/2$. Therefore, the two crossover lines exhibit the following asymptotic scaling behavior:
\be
\ba
\frac{\delta P^{\pm}}{P_c}\sim \pm 0.101\left(\frac{T}{T_c}-1\right)^{3/2}.
\ea
\ee
The convergence of the two prefactors to the same value further indicates that the two crossover lines become asymptotically symmetric with respect to the critical isochore.

More importantly, the scaling exponent obtained from the local maxima of $S(0)$ coincides with that previously obtained from the local maxima of the isothermal compressibility~\cite{BAM}, as given in Eq.~(\ref{eq57}). This agreement indicates that the microscopic density fluctuations of black hole molecules reproduce the same near-critical scaling behavior as that obtained from macroscopic thermodynamic response functions. Nevertheless, having the same scaling exponent does not necessarily imply that the two criteria yield identical crossover lines. This can be understood by distinguishing the roles of the scaling exponent and the prefactor. The exponent $3/2$ characterizes the asymptotic scaling behavior of the crossover lines near the critical point and represents a universal feature of the critical behavior. In contrast, the prefactor determines the leading-order amplitude of the deviation from the critical isochore and is generally nonuniversal, depending on the underlying microscopic interaction model. Consequently, different prefactors can give rise to distinct crossover lines even when they share the same critical scaling exponent. Our results therefore demonstrate that the universal scaling behavior of the supercritical crossover, previously established from macroscopic thermodynamic response functions, can also be recovered from the microscopic spatial correlations between black hole molecules, while the precise location of the crossover lines retains a dependence on the specific microscopic description.

\section{Conclusions and Discussions}
\label{conanddiss}
In this work, we have investigated the phase behavior of charged AdS black holes in both the subcritical and supercritical regimes from the perspective of the effective interactions between black hole molecules. By employing the Lennard–Jones potential as an effective description of intermolecular interactions, we numerically calculated the radial distribution function within the Percus–Yevick approximation, from which the static structure factor at zero wave number was further obtained. The latter provides a microscopic criterion for characterizing the supercritical crossover behavior of charged AdS black holes, also known as the Nishikawa line.

Below the critical point, we found that the coexisting small and large black holes exhibit distinct radial distribution functions, reflecting their different microscopic structural properties. The first-order phase transition between the two phases is therefore accompanied not only by a discontinuous change in the molecular number density but also by a discontinuous change in the spatial correlations between black hole molecules. As the system approaches the critical point along the phase coexistence curve, the structural distinction between the two phases gradually disappears, and their radial distribution functions merge into a single one at the critical point.

Beyond the critical point, although the discontinuous change in the radial distribution function disappears due to the single-phase nature of the supercritical regime, the local maxima of $S(0)$ still provide a means of identifying the crossover between small-black-hole-like and large-black-hole-like behavior. We found that the previously proposed Lennard–Jones potential, despite qualitatively capturing the structural properties of black hole molecules, fails to accurately reproduce the locations of these maxima in the vicinity of the critical point. This motivated us to reconsider the determination of the effective interaction potential. By treating the effective occupancy fraction as an adjustable parameter while retaining both the functional form of the Lennard–Jones potential and the mean-field constraint on the attractive interaction, we obtained a modified potential for which $S(0)$ reaches a local maximum at the critical point along both the critical isotherm and the critical isobar.

With the modified interaction potential, the resulting Nishikawa lines originate from the critical point and extend into the supercritical regime, providing continuous extensions of the phase coexistence curve. However, although the Nishikawa lines obtained along isothermal and isobaric paths nearly coincide, they do not necessarily coincide with those obtained along paths parallel to the critical isochore. This path dependence reflects the fact that the supercritical crossover is not a genuine phase transition and therefore does not possess a unique phase boundary. More importantly, the Nishikawa lines obtained from the modified interaction potential between black hole molecules exhibit good agreement with the Widom lines determined from macroscopic thermodynamic quantities. This agreement suggests that the macroscopic supercritical crossover behavior of charged AdS black holes can be understood, at least within the effective molecular description, in terms of their microscopic intermolecular interactions.

Another important finding of this work concerns the near-critical scaling behavior of the supercritical crossover lines. By examining the local maxima of $S(0)$ along thermodynamic paths parallel to the critical isochore, we identified two Nishikawa lines that become asymptotically symmetric with respect to the critical isochore and obey the scaling relation $\delta P^{\pm}/P_c \sim \pm 0.101(T/T_c-1)^{3/2}$. Remarkably, the scaling exponent coincides with that of the $L^+$ and $L^-$ lines previously obtained from the maxima of the isothermal compressibility~\cite{BAM}, although the corresponding prefactors are different. The agreement in the scaling exponent suggests that the universal scaling behavior previously established from macroscopic thermodynamic response functions can also be recovered from the microscopic spatial correlations between black hole molecules. Meanwhile, the scaling prefactor is a nonuniversal quantity that characterizes the amplitude of the deviation of the crossover lines from the critical isochore and depends on the criterion used to identify the supercritical crossover.

Our results also provide a new perspective on the construction of effective interaction potentials for black hole molecules. In addition to the macroscopic equation of state and the thermodynamic scalar curvature, the microscopic structural properties and their associated critical and supercritical behavior can provide further constraints on the effective interaction potential. In particular, the recovery of the near-critical scaling behavior offers a further test of the modified interaction potential beyond the usual critical-point conditions used to determine its parameters. Nevertheless, the interaction potential adopted here remains phenomenological, and the radial distribution function is calculated within an approximate integral-equation framework. Further investigations of alternative interaction potentials, more accurate descriptions of spatial correlations, and the behavior of the static structure factor in the critical limit would be valuable for establishing a more comprehensive microscopic description of black hole phase transitions.

In conclusion, our findings establish a connection between the effective microscopic intermolecular interactions and the macroscopic phase behavior of charged AdS black holes, extending the microscopic interpretation of black hole thermodynamics from the subcritical regime into the supercritical regime.



\section*{Acknowledgments}

C. H. Liu acknowledges support from the National Natural Science Foundation of China under Grant Nos.~12547167 and 12234019, from the Science and Technology Development Plan Project of Jilin Province under Grant No. SKL 202302029, and from the Postdoctoral Fellowship Program and the China Postdoctoral Science Foundation under Grant No.~GZC20261834.

\appendix

\section{Derivation of the Percus--Yevick
Integro-Differential Equation}

\label{AppendixPY}

Here, we present a detailed derivation of
Eqs.~(\ref{eq10})--(\ref{eq12})~\cite{BAZ,BBA,BBG,BBH,BBI,BBJ}, which are employed to calculate the
radial distribution function of charged AdS black holes.
\subsection{Radial Distribution Function and Potential
of Mean Force}

The radial distribution function $g(r_{12})$ describes
the spatial distribution of molecules around a reference
molecule. Specifically, it characterizes the probability
density of finding another molecule at a distance
$r_{12}$ from the reference molecule relative to that
in an uncorrelated system with the same average number
density. Here, $r_{ij}=|\mathbf{r}_i-\mathbf{r}_j|$
denotes the separation between molecules $i$ and $j$. The radial distribution
function can be expressed as~\cite{BAZ,BBA,BBG,BBH,BBI,BBJ}
\begin{equation}
\label{PY1}
g(r_{12})=
\frac{V^2}{Q_N}
\int e^{-\beta U}
\,d\mathbf{r}_3\cdots d\mathbf{r}_N,
\end{equation}
where $V$ is the volume of the system,
$N$ is the total number of molecules,
$\beta=1/(k_B T)$ is the inverse temperature, and
$U$ is the total potential energy of the system.
The configurational partition function $Q_N$ is given by
\begin{equation}
\label{PY2}
Q_N=\int e^{-\beta U}
\,d\mathbf{r}_1\cdots d\mathbf{r}_N,
\end{equation}
which accounts for all possible molecular configurations.
In the numerator of Eq.~\eqref{PY1}, the positions of
molecules 1 and 2 are fixed at a separation $r_{12}$,
while the integration over
$\mathbf{r}_3,\ldots,\mathbf{r}_N$ accounts for all
possible configurations of the remaining molecules.
Therefore, $g(r_{12})$ characterizes how molecular
interactions influence the spatial distribution of a
pair of molecules in the presence of all other molecules.

Assuming pairwise additive interactions, the total
potential energy can be written as
\begin{equation}
\label{PY3}
U=\frac{1}{2}\sum_{i\neq j}u(r_{ij}),
\end{equation}
where $u(r_{ij})$ denotes the interaction potential
between molecules $i$ and $j$.

In a system containing many interacting molecules,
the spatial correlation between two selected molecules
is influenced not only by their direct pair interaction
but also by their interactions with the surrounding
molecules. To account for these collective effects,
we introduce the potential of mean force $W(r_{12})$,
which is defined through the radial distribution
function as~\cite{BAZ,BBA,BBG,BBH,BBI,BBJ}
\begin{equation}
\label{PY4}
g(r_{12})=e^{-\beta W(r_{12})}.
\end{equation}
Unlike the direct pair potential $u(r_{12})$, the
potential of mean force incorporates both the direct
interaction between the selected molecules and the
statistical influence of the surrounding molecules.

To illustrate the physical meaning of $W(r_{12})$,
we consider two molecules fixed at positions
$\mathbf{r}_1$ and $\mathbf{r}_2$. The instantaneous
force acting on either molecule depends on the spatial
configuration of all other molecules. Combining
Eqs.~\eqref{PY1} and~\eqref{PY4} and taking the
gradient with respect to $\mathbf{r}_i$, we obtain
\begin{equation}
\label{PY5}
-\nabla_i W(r_{12})=
\frac{
\displaystyle\int
(-\nabla_i U)e^{-\beta U}
\,d\mathbf{r}_3\cdots d\mathbf{r}_N
}{
\displaystyle\int
e^{-\beta U}
\,d\mathbf{r}_3\cdots d\mathbf{r}_N
},
\end{equation}
where $i=1,2$, and $-\nabla_i U$ denotes the total
force acting on molecule $i$. The right-hand side
of Eq.~\eqref{PY5} represents the average force acting
on molecule $i$ over all possible configurations of
the surrounding molecules, weighted by their Boltzmann
factors. Thus, the negative gradient of the potential
of mean force gives the conditional average force
acting on either of the two selected molecules.

\subsection{Ornstein--Zernike Equation and
Percus--Yevick Approximation}

To determine the radial distribution function, it is
convenient to introduce the total correlation function
\begin{equation}
\label{PY6}
h(r_{12})=g(r_{12})-1,
\end{equation}
which measures the deviation from an uncorrelated
spatial distribution. The total correlation can be
separated into two contributions, namely, the direct
correlation between molecules 1 and 2, described by
the direct correlation function $c(r_{12})$, and
the indirect correlation mediated by the surrounding
molecules. This decomposition is expressed by the
Ornstein--Zernike (OZ) equation~\cite{BAZ,BBA,BBG,BBH,BBI,BBJ},
\begin{equation}
\label{PY7}
h(r_{12})=c(r_{12})
+\rho\int c(r_{13})h(r_{32})\,d\mathbf{r}_3,
\end{equation}
where $\rho=N/V$ is the average number density,
identified with $\rho=1/v$ in the black hole molecular
model considered in the main text. The integral term
accounts for the indirect correlations transmitted
through intermediate molecules.

Using Eq.~\eqref{PY6}, the OZ equation can be
rewritten as
\begin{equation}
\label{PY8}
g(r_{12})-1=c(r_{12})
+\rho\int c(r_{13})
\left[g(r_{32})-1\right]d\mathbf{r}_3.
\end{equation}
However, the OZ equation alone is insufficient to
determine the radial distribution function, since it
contains two unknown functions, $g(r)$ and $c(r)$.
An additional relation connecting these two functions
with the intermolecular interaction potential $u(r)$
is therefore required.

To obtain such a relation, we separate the direct
pair potential from the potential of mean force and
introduce the cavity function
\begin{equation}
\label{PY9}
y(r_{12})=
e^{-\beta[W(r_{12})-u(r_{12})]}.
\end{equation}
This function accounts for the statistical influence
of the surrounding molecules after the Boltzmann
factor associated with the direct pair interaction
has been factored out. Using Eq.~\eqref{PY4}, we have
\begin{equation}
\label{PY10}
y(r_{12})=e^{\beta u(r_{12})}g(r_{12}).
\end{equation}
Within the Percus--Yevick (PY) approximation, the
cavity function is approximated by
\begin{equation}
\label{PY11}
y(r_{12})\approx 1+h(r_{12})-c(r_{12})
=g(r_{12})-c(r_{12}).
\end{equation}
This approximation provides the closure relation
required to solve the OZ equation.

Introducing the Mayer function
\begin{equation}
\label{PY12}
f_{\mathrm{M}}(r)=e^{-\beta u(r)}-1,
\end{equation}
we can express the direct correlation function and
the radial distribution function within the PY
approximation as
\begin{align}
\label{PY13}
c(r)&=f_{\mathrm{M}}(r)y(r),\\
\label{PY14}
g(r)&=\left[1+f_{\mathrm{M}}(r)\right]y(r).
\end{align}
Substituting Eqs.~\eqref{PY13} and~\eqref{PY14}
into Eq.~\eqref{PY8}, we obtain
\begin{equation}
\label{PY15}
\begin{aligned}
y(r_{12})=1+\rho\int&
f_{\mathrm{M}}(r_{13})y(r_{13})
\big[
f_{\mathrm{M}}(r_{32})y(r_{32})
+y(r_{32})-1
\big]
\,d\mathbf{r}_3.
\end{aligned}
\end{equation}
This is the PY integral equation, which provides a
self-consistent description of molecular correlations
in terms of the intermolecular interaction potential.
Using Eq.~\eqref{PY12}, we can further rewrite
Eq.~\eqref{PY15} as
\begin{equation}
\label{PY16}
\begin{aligned}
y(r_{12})=1+\rho\int&
f_{\mathrm{M}}(r_{13})y(r_{13})
\left[
e^{-\beta u(r_{32})}y(r_{32})-1
\right]
\,d\mathbf{r}_3.
\end{aligned}
\end{equation}

\subsection{Reduction to the Integro-Differential
Equation}

To facilitate the numerical calculation of the radial
distribution function, we introduce the auxiliary
function
\begin{equation}
\label{PY17}
H(r)=ry(r)=rg(r)e^{\beta u(r)},
\end{equation}
which reproduces Eq.~(\ref{eq12}) in the main text.

In addition, the three-dimensional integral in Eq.~\eqref{PY16}
can be reduced to radial integrals. For convenience,
we introduce the notation
\begin{equation}
\label{PY18}
r=r_{12},\qquad s=r_{13},\qquad t=r_{32}.
\end{equation}
Taking molecule 1 as the origin of the spherical
coordinate system and the direction from molecule 1
to molecule 2 as the polar axis, we denote by $\theta$
the angle between $\mathbf{r}_2-\mathbf{r}_1$ and
$\mathbf{r}_3-\mathbf{r}_1$. According to the law of
cosines, we have
\begin{equation}
\label{PY19}
t^2=r^2+s^2-2rs\cos\theta,
\end{equation}
which yields
\begin{equation}
\label{PY20}
t\,dt=rs\sin\theta\,d\theta.
\end{equation}
The volume element in spherical coordinates is given by
\begin{equation}
\label{PY21}
d\mathbf{r}_3=s^2\sin\theta\,ds\,d\theta\,d\phi.
\end{equation}
Integrating over the azimuthal angle $\phi$ and
changing the integration variable from $\theta$ to
$t$, we obtain
\begin{equation}
\label{PY22}
\int d\mathbf{r}_3\,(\cdots)
=\frac{2\pi}{r}\int_0^\infty s\,ds
\int_{|s-r|}^{s+r}t\,dt\,(\cdots),
\end{equation}
where the lower and upper integration limits correspond
to $\theta=0$ and $\theta=\pi$, respectively.

Accordingly, Eq.~\eqref{PY16} becomes
\begin{equation}
\label{PY23}
\begin{aligned}
y(r)=1+\frac{2\pi\rho}{r}
\int_0^\infty&
s f_{\mathrm{M}}(s)y(s)
\int_{|s-r|}^{s+r}
t\left[e^{-\beta u(t)}y(t)-1\right]
dt\,ds.
\end{aligned}
\end{equation}
Multiplying both sides of Eq.~\eqref{PY23} by $r$
and using Eqs.~\eqref{PY12} and~\eqref{PY17},
we obtain
\begin{equation}
\label{PY24}
\begin{aligned}
H(r)=r-2\pi\rho
\int_0^\infty
\left[1-e^{-\beta u(s)}\right]H(s)\times\int_{|s-r|}^{s+r}
\left[H(t)e^{-\beta u(t)}-t\right]
dt\,ds.
\end{aligned}
\end{equation}

To further simplify Eq.~\eqref{PY24}, we differentiate
both sides with respect to $r$. According to the
Leibniz integral rule, we have
\begin{equation}
\label{PY25}
\begin{aligned}
&\frac{d}{dr}
\int_{|s-r|}^{s+r}
\left[H(t)e^{-\beta u(t)}-t\right]dt
\\
&\quad=H(s+r)e^{-\beta u(s+r)}-(s+r)+
\left[
H(|s-r|)e^{-\beta u(|s-r|)}-|s-r|
\right]\frac{s-r}{|s-r|}
\\
&\quad=H(s+r)e^{-\beta u(s+r)}
+H(|s-r|)e^{-\beta u(|s-r|)}
\frac{s-r}{|s-r|}-2s,
\end{aligned}
\end{equation}
where we have used
\begin{equation}
\label{PY26}
\frac{d|s-r|}{dr}
=-\frac{s-r}{|s-r|},
\qquad s\neq r.
\end{equation}
Substituting Eq.~\eqref{PY25} into the derivative
of Eq.~\eqref{PY24}, we finally obtain
\begin{equation}
\label{PY27}
\begin{aligned}
H'(r)=1-2\pi\rho
\int_0^\infty&
\left[1-e^{-\beta u(s)}\right]H(s)
\Bigg[
H(s+r)e^{-\beta u(s+r)}
\\
&+H(|s-r|)e^{-\beta u(|s-r|)}
\frac{s-r}{|s-r|}-2s
\Bigg]ds,
\end{aligned}
\end{equation}
which is precisely Eq.~(\ref{eq10}) in the main text.

Furthermore, setting $r=0$ in Eq.~\eqref{PY24},
we find that the upper and lower limits of the inner
integral coincide, yielding the boundary condition
\begin{equation}
\label{PY28}
H(0)=0.
\end{equation}
Integrating $H'(r)$ from $0$ to $r$ therefore gives
\begin{equation}
\label{PY29}
H(r)=\int_0^r H'(t)\,dt,
\end{equation}
which reproduces Eq.~(\ref{eq11}) in the main text.

Equations~\eqref{PY17}, \eqref{PY27},
and~\eqref{PY29} constitute the set of equations
employed in Sec.~\ref{TradialDF}. For a given intermolecular
interaction potential $u(r)$, temperature $T$,
and average number density $\rho$, the auxiliary
function $H(r)$ can be determined numerically using
the iterative procedure described in Sec.~\ref{TradialDF}.
The radial distribution function is then obtained
from
\begin{equation}
\label{PY30}
g(r)=\frac{H(r)}{r}e^{-\beta u(r)}.
\end{equation}

\providecommand{\FxFigNumber}{12}
\providecommand{\FxNum}[1]{\mbox{\textcircled{\scriptsize #1}}}
\section{ Detailed Descriptions of Various Supercritical Crossover Lines}
\label{fxt:construction}

Here, we provide a detailed description of the various supercritical crossover lines for charged AdS black holes presented in Fig.~\ref{Fig12}. These include the
Widom lines determined from the local maxima of the scaled variance~\cite{BAJ}, the Lee--Yang zeros~\cite{BAK}, the isothermal compressibility $\kappa_T$, and the isobaric heat capacity $C_P$, as well as
the Nishikawa lines determined from the local maxima of the zero-wave-number static structure factor $S(0)$ and the kinetic crossover lines determined from the autocorrelation
time~\cite{BAL}. We also discuss the $L^{\pm}$ lines identified from the local maxima of the isothermal compressibility along thermodynamic paths parallel to the critical isochore~\cite{BAM}. For each crossover line, we introduce its physical definition and present the corresponding analytical derivation or numerical procedure used to determine its location in the $P$--$T$ phase diagram.

\subsection{Equation of state and peak conditions}

In terms of the specific volume $v=2r_h$, the equation of state and its
inverse in temperature are
\be
\ba
\label{fxt:eos}
 P(T,v)=\frac{T}{v}-\frac{1}{2\pi v^2}+\frac{2Q^2}{\pi v^4},
 \qquad
 T(P,v)=Pv+\frac{1}{2\pi v}-\frac{2Q^2}{\pi v^3}.
\ea
\ee
The critical values are
\begin{equation}
 v_c=2\sqrt{6}\,Q,\qquad
 T_c=\frac{\sqrt{6}}{18\pi Q},\qquad
 P_c=\frac{1}{96\pi Q^2}.
\end{equation}
For later use, define the common denominator
\begin{equation}
 D=2\pi Pv^4-v^2+12Q^2
   =2\bigl(\pi Tv^3-v^2+8Q^2\bigr),
 \label{fxt:D}
\end{equation}
where the second equality holds on the equation of state. Then
\be
\ba
\label{eqa4}
 \left(\frac{\partial P}{\partial v}\right)_T
 =-\frac{D}{2\pi v^5},\qquad
 \left(\frac{\partial T}{\partial v}\right)_P
 =\frac{D}{2\pi v^4}.
\ea
\ee
The mechanical stability condition 
$(\partial P/\partial v)_T<0$ requires $D>0$.
According to Eq.~(\ref{eqa4}), $v$ therefore varies
monotonically with $P$ at fixed $T$ and with $T$ at fixed $P$.
Consequently, the local maxima along the isothermal and isobaric
paths can equivalently be determined by varying $v$ at fixed
$T$ and fixed $P$, respectively.

\subsection{Isothermal compressibility \FxNum{5}}

Using the thermodynamic volume $V=\pi v^3/6$, we obtain
\begin{equation}
 \kappa_T=-\frac{1}{V}\left(\frac{\partial V}{\partial P}\right)_T
 =-\frac{3}{v}\left(\frac{\partial v}{\partial P}\right)_T
 =\frac{6\pi v^4}{D}.
 \label{fxt:kappa}
\end{equation}
The subscript $T$ indicates that the derivative defining
$\kappa_T$ is taken at fixed temperature.
Once evaluated at each thermodynamic state, $\kappa_T$
can be examined along the following paths to identify
its local maxima.

\paragraph{Panel (a).}
At fixed $T$, differentiating 
$\kappa_T$ with respect to $v$ yields
\begin{equation}
\left(\frac{\partial\kappa_T}{\partial v}\right)_T
=\frac{12\pi v^3}{D^2}
\left(\pi Tv^3-2v^2+32Q^2\right).
\end{equation}
Setting this derivative to zero and substituting the 
resulting temperature into Eq.~(\ref{fxt:eos}), we obtain
\begin{equation}
 T=\frac{2v^2-32Q^2}{\pi v^3},\qquad
 P=\frac{3v^2-60Q^2}{2\pi v^4},\qquad
 v_c<v<4\sqrt{3}\,Q.
 \label{fxt:kappaT}
\end{equation}
At the stationary points, the second derivative of
$\kappa_T$ with respect to $v$ is negative for
$v_c<v<4\sqrt{3}\,Q$ and positive for $v>4\sqrt{3}\,Q$.
Therefore, only the former branch corresponds to the
local maxima of $\kappa_T$.

\paragraph{Panel (b).}
At fixed $P$,
\begin{equation}
 \left(\frac{\partial\kappa_T}{\partial v}\right)_P
 =\frac{12\pi v^3(v_c^2-v^2)}{D^2}.
\end{equation}
For every $P>P_c$ the derivative changes from positive to negative at
$v=v_c$. The isobaric maxima therefore lie on the critical isochore
\begin{equation}
 P=P(v_c,T)=P_c+\frac{T-T_c}{v_c}.
 \label{fxt:isochore}
\end{equation}

\subsection{Paths parallel to the critical isochore \FxNum{1} and \FxNum{8}}

Following Wang et al.~\cite{BAM}, we locate maxima of $\kappa_T$
along paths of constant pressure offset
\begin{equation}
 \delta P=P-P(v_c,T).
\end{equation}
The sign of $\delta P$ specifies the side of the critical
isochore at the same temperature. Since $\delta P$ is held
fixed along each path and
$P(v_c,T)=P_c+(T-T_c)/v_c$, we have $(\left.{dP}/{dT}\right)|_{\delta P}
={1}/{v_c}$.
Applying the chain rule to the equation of state, we obtain
\begin{align}
\left.\frac{dP}{dT}\right|_{\delta P}
&=\left(\frac{\partial P}{\partial T}\right)_v
+\left(\frac{\partial P}{\partial v}\right)_T
\left.\frac{dv}{dT}\right|_{\delta P}
\nonumber\\
&=\frac{1}{v}-\frac{D}{2\pi v^5}
\left.\frac{dv}{dT}\right|_{\delta P}.
\end{align}
Substituting $(\left.dP/dT\right)|_{\delta P}=1/v_c$
into the above equation yields
\begin{equation}
\left.\frac{dv}{dT}\right|_{\delta P}
=\frac{2\pi v^4(v_c-v)}{v_cD}.
\end{equation}
Along each path, both $P$ and $v$ vary with $T$.
Regarding $\kappa_T$ as a function of $P$ and $v$,
we apply the chain rule to obtain
\begin{align}
\left.\frac{d\kappa_T}{dT}\right|_{\delta P}
&=\left(\frac{\partial\kappa_T}{\partial P}\right)_v
\left.\frac{dP}{dT}\right|_{\delta P}
+\left(\frac{\partial\kappa_T}{\partial v}\right)_P
\left.\frac{dv}{dT}\right|_{\delta P}
\nonumber\\
&=\frac{12\pi^2v^7}{v_cD^3}
\left[2(v_c-v)^2(v_c+v)-vD\right].
\end{align}
Setting this derivative to zero and using the equation
of state, we obtain the parametric expressions for
the stationary points:
\begin{align}
P_L(v)&=\frac{v^2-12Q^2}{2\pi v^4}
+\frac{(v_c-v)^2(v_c+v)}{\pi v^5},
\\
T_L(v)&=T(P_L(v),v)=P_L(v)v+\frac{1}{2\pi v}-\frac{2Q^2}{\pi v^3}.
\end{align}
At the stationary points, the sign of the second
derivative of $\kappa_T$ along the paths of fixed
$\delta P$ is determined by $2v^2-v_cv-5v_c^2$.
This expression is negative for
$0<v<(1+\sqrt{41})v_c/4$, within which the
mechanically stable stationary points correspond
to local maxima of $\kappa_T$. The local maxima with $v<v_c$ and $v>v_c$ give
the $L^+$ ($\delta P>0$, \FxNum{1}) and $L^-$
($\delta P<0$, \FxNum{8}) lines, respectively.

\subsection{Projection of complex branch points \FxNum{2}}

Following Xu and Mann~\cite{BAK}, the Widom line
can be constructed by projecting the complex
singularities of the Gibbs free energy onto the
real thermodynamic phase plane. To determine
these singularities, we keep $P$ real and extend
the specific volume $v$ into the complex plane.
Using the thermodynamic relation
$(\partial G/\partial T)_P=-S_{\mathrm{BH}}$,
we obtain
\begin{equation}
\left(\frac{\partial^2G}{\partial T^2}\right)_P
=-\left(\frac{\partial S_{\mathrm{BH}}}{\partial T}\right)_P
=-\frac{\pi v}{2}
\left[\left(\frac{\partial T}{\partial v}\right)_P\right]^{-1}.
\end{equation}
Therefore, the singularities are determined by
$(\partial T/\partial v)_P=0$, which, according
to the equation of state, gives
\begin{equation}
2\pi Pv^4-v^2+12Q^2=0.
\end{equation}
For $0<P<P_c$, the two positive real solutions
correspond to the spinodal points and merge at
$v=v_c$ when $P=P_c$. For $P>P_c$, these solutions
become complex and are given by
\begin{equation}
v_\pm(P)=
\left(
\frac{1\pm i\sqrt{96\pi PQ^2-1}}{4\pi P}
\right)^{1/2}.
\end{equation}
Substituting these complex solutions into the
equation of state yields the corresponding
complex temperatures,
\begin{equation}
T_\pm(P)=Pv_\pm(P)+\frac{1}{2\pi v_\pm(P)}
-\frac{2Q^2}{\pi v_\pm^3(P)}.
\end{equation}
Since $T_+(P)$ and $T_-(P)$ are complex conjugates,
they have the same real part. The Widom line
is then obtained by projecting the complex
temperatures onto the real temperature axis,
namely,
\begin{equation}
T_{\mathrm{LY}}(P)=\operatorname{Re}[T_+(P)],
\qquad P>P_c.
\end{equation}
Unlike the crossover lines determined from the
local maxima of thermodynamic response functions,
this Widom line is independent of the choice
between isothermal and isobaric scanning paths.
Consequently, the same curve is presented in
both panels of Fig.~\ref{Fig12}.

\subsection{Scaled variance \FxNum{3}}

Following Zhao et al.~\cite{BAJ}, we define
$k_n=(\partial^n G/\partial T^n)_{P,Q}$ using the equilibrium Gibbs free
energy. Since $k_1=-S_{\mathrm{BH}}$, $k_2=-C_P/T$ and
$S_{\mathrm{BH}}=\pi v^2/4$, the scaled variance is
\begin{equation}
 \Omega=\frac{k_2}{k_1}=\frac{C_P}{T S_{\mathrm{BH}}}
 =\frac{2}{v}\left(\frac{\partial v}{\partial T}\right)_P
 =\frac{4\pi v^3}{D}.
 \label{fxt:omega}
\end{equation}

\paragraph{Panel (a).}
At fixed $T$,
\begin{equation}
 \left(\frac{\partial\Omega}{\partial v}\right)_T
 =\frac{8\pi v^2(v_c^2-v^2)}{D^2}.
\end{equation}
The maximum occurs at $v=v_c$ for every $T>T_c$. Thus curve~\FxNum{3}
in Fig.~\ref{Fig12}(a) and curve~\FxNum{5} in Fig.~\ref{Fig12}(b) lie on precisely the same
critical isochore, Eq.~\eqref{fxt:isochore}.

\paragraph{Panel (b).}
At fixed $P$,
\begin{equation}
 \left(\frac{\partial\Omega}{\partial v}\right)_P
 =\frac{4\pi v^2(36Q^2-v^2-2\pi Pv^4)}{D^2}.
\end{equation}
Since $36Q^2-v^2-2\pi Pv^4$ decreases monotonically
with $v$ for $P>0$ and $v>0$, the derivative
$(\partial\Omega/\partial v)_P$ changes from positive
to negative at its unique positive zero.
The corresponding local maximum is determined by
\begin{equation}
v_\Omega^2(P)=
\frac{72Q^2}{1+\sqrt{1+288\pi P Q^2}},
\qquad
T_\Omega(P)=T\bigl(P,v_\Omega(P)\bigr),
\qquad P>P_c.
\end{equation}

\subsection{Isobaric heat capacity \FxNum{6}}

The heat capacity at each equilibrium state is
\begin{equation}
 C_P=T\left(\frac{\partial S_{\mathrm{BH}}}{\partial T}\right)_P
 =\frac{\pi^2 T v^5}{D}.
 \label{fxt:cp}
\end{equation}
The pressure is held fixed in the definition of $C_P$ in both panels.
In Fig.~\ref{Fig12}(a), we compare this response at different pressures on the same isotherm. In Fig.~\ref{Fig12}(b), we compare it at different temperatures on the
same isobar.

\paragraph{Panel (a).}
At fixed $T$,
\begin{equation}
 \left(\frac{\partial C_P}{\partial v}\right)_T
 =\frac{2\pi^2 T v^4}{D^2}
       \left(2\pi Tv^3-3v^2+40Q^2\right).
\end{equation}
Setting $(\partial C_P/\partial v)_T=0$ and using
the equation of state, we obtain the parametric
expressions for the stationary points:
\begin{equation}
 T=\frac{3v^2-40Q^2}{2\pi v^3},\qquad
 P=\frac{v^2-18Q^2}{\pi v^4}.
 \label{fxt:cpT}
\end{equation}
To determine which stationary points correspond to
local maxima of $C_P$, we evaluate the second
derivative at these points, which yields
\begin{equation}
\left(\frac{\partial^2 C_P}{\partial v^2}\right)_T
=\frac{6\pi^2Tv^3}{D^2}
\left(v^2-40Q^2\right).
\end{equation}
Therefore, for $T>T_c$, the local maxima of $C_P$
correspond to $v_c<v<2\sqrt{10}\,Q$, whereas the
local minima correspond to $v>2\sqrt{10}\,Q$.
As the temperature increases, the local maximum
and minimum merge at $v=2\sqrt{10}\,Q$ and disappear
beyond this point. Consequently, the crossover line
defined by the local maxima of $C_P$ terminates at
\begin{equation}
 T_{\mathrm{end}}^{(a)}
 =\frac{1}{2\sqrt{10}\,\pi Q},\qquad
 P_{\mathrm{end}}^{(a)}
 =\frac{11}{800\pi Q^2}.
 \label{fxt:endA}
\end{equation}

\paragraph{Panel (b).}
Substituting $T(P,v)$ into Eq.~\eqref{fxt:cp} gives
\begin{equation}
 C_P=\frac{\pi v^2(2\pi Pv^4+v^2-4Q^2)}{2D},\qquad
 \left(\frac{\partial C_P}{\partial v}\right)_P
 =\frac{\pi v}{D^2}F(v,P),
\end{equation}
where
\begin{equation}
 F(v,P)=4\pi^2P^2v^8-4\pi Pv^6+
 (80\pi P Q^2-1)v^4+24Q^2v^2-48Q^4.
 \label{fxt:F}
\end{equation}
Setting $(\partial C_P/\partial v)_P=0$ gives the
stationary condition $F(v,P)=0$. To determine which
stationary points correspond to local maxima of $C_P$,
we evaluate the second derivative at these points,
which yields
\begin{equation}
\left(\frac{\partial^2 C_P}{\partial v^2}\right)_P
=\frac{\pi v}{D^2}
\left(\frac{\partial F}{\partial v}\right)_P.
\end{equation}
Therefore, for each fixed pressure $P>P_c$, the local
maximum of $C_P$, when it exists, is determined by
solving $F(v,P)=0$ subject to the condition
$(\partial F/\partial v)_P<0$. The corresponding
temperature is obtained from Eq.~\eqref{fxt:eos}.

As in the case of isothermal paths, the local maximum
and minimum of $C_P$ approach each other as the pressure
increases and eventually merge, at which point both
the first and second derivatives of $C_P$ with respect
to $v$ at fixed $P$ vanish. Therefore, the endpoint
of the crossover line is determined by the simultaneous
conditions
\begin{equation}
F(v,P)=0,\qquad
\left(\frac{\partial F}{\partial v}\right)_P=0.
\end{equation}
Solving these equations numerically and using the
equation of state, we obtain
\begin{equation}
 T_{\mathrm{end}}^{(b)}\simeq\frac{0.05559312}{Q},
 \qquad
 P_{\mathrm{end}}^{(b)}\simeq\frac{0.005301381}{Q^2}.
 \label{fxt:endB}
\end{equation}
For $P>P_{\mathrm{end}}^{(b)}$, $C_P$ no longer
exhibits a local maximum along an isobar, and hence
the corresponding crossover line cannot be extended
beyond this endpoint.

\subsection{Kinetic crossover \FxNum{7}}
\label{sec:kinetic-heun}
Following Ref.~\cite{BAL}, the kinetic crossover
line is determined from the local maxima of the
autocorrelation time of the black hole horizon radius.
The stochastic dynamics of the horizon radius $r_h$
is governed by the generalized free energy landscape
\begin{equation}
G(r_h;T,P)
=
\frac{r_h}{2}
+\frac{Q^2}{2r_h}
+\frac{4\pi P}{3}r_h^3
-\pi T r_h^2.
\end{equation}
In the overdamped limit, the evolution of the horizon
radius is described by the Langevin equation
\begin{equation}
\zeta\frac{dr_h}{dt}
=
-\frac{\partial G(r_h;T,P)}{\partial r_h}
+\eta(t),
\end{equation}
where $\zeta$ is the damping coefficient and $\eta(t)$
is Gaussian white noise satisfying the
fluctuation--dissipation relation
\begin{equation}
\langle\eta(t)\rangle=0,\qquad
\langle\eta(t)\eta(t')\rangle
=2\zeta T\delta(t-t').
\end{equation}
The corresponding stochastic differential equation
can be written as
\begin{equation}
dr_h
=
f(r_h;T,P)dt
+\sqrt{\frac{2T}{\zeta}}\,dW_t,
\end{equation}
where $W_t$ is a standard Wiener process and the drift term $f(r_h;T,P)$ is determined by the gradient of the generalized free energy,
\begin{equation}
f(r_h;T,P)
=-\frac{1}{\zeta}
\frac{\partial G(r_h;T,P)}{\partial r_h}=
\frac{1}{\zeta}
\left(
-\frac{1}{2}
+\frac{Q^2}{2r_h^2}
-4\pi P r_h^2
+2\pi T r_h
\right).
\end{equation}

To numerically integrate the Langevin equation, we
employ the Heun method, which is a predictor--corrector
scheme. Specifically, we discretize time as
$t_n=n\Delta t$, where $\Delta t$ is the integration
time step, and denote the horizon radius at time
$t_n$ by $r_n$. At each time step, the Wiener increment
is generated as $\Delta W_n=\sqrt{\Delta t}\,\xi_n$,
where $\xi_n$ is an independent standard normal
random variable. Given the horizon radius $r_n$ at time $t_n$,
we first obtain a predicted value $\bar{r}_{n+1}$
at time $t_{n+1}$ using the Euler scheme,
\begin{equation}
\bar{r}_{n+1}
=
r_n+f(r_n;T,P)\Delta t
+\sqrt{\frac{2T\Delta t}{\zeta}}\,\xi_n.
\end{equation}
The horizon radius at time $t_{n+1}$ is then obtained
by averaging the drift terms evaluated at the current
and predicted horizon radii,
\begin{equation}
r_{n+1}
=
r_n+
\frac{\Delta t}{2}
\left[
f(r_n;T,P)+f(\bar{r}_{n+1};T,P)
\right]
+\sqrt{\frac{2T\Delta t}{\zeta}}\,\xi_n,
\end{equation}
where the same Wiener increment is used in both
the predictor and corrector steps. By iterating
this procedure, we generate stochastic trajectories
of the black hole horizon radius on the generalized
free energy landscape.

To characterize the relaxation dynamics of the horizon
radius, we consider fluctuations around the minimum
$r_e$ of the generalized free energy, determined by
$\partial G/\partial r_h|_{r_e}=0$ and
$\partial^2 G/\partial r_h^2|_{r_e}>0$.
The autocorrelation function is defined as
\begin{equation}
C(t;T,P)
=
\left\langle
[r_h(t)-r_e][r_h(0)-r_e]
\right\rangle,
\end{equation}
where $\langle\cdot\rangle$ denotes the ensemble average. For sufficiently small fluctuations around $r_e$,
the Langevin equation can be linearized as
\begin{equation*}
\frac{d\delta r_h}{dt}
=
-\frac{G''(r_e)}{\zeta}\delta r_h
+\frac{1}{\zeta}\eta(t),
\end{equation*}
where $\delta r_h=r_h-r_e$ and
$G''(r_e)=\partial^2G/\partial r_h^2|_{r_e}$.
The formal solution of the linearized Langevin equation
is given by
\begin{equation*}
\delta r_h(t)
=
\delta r_h(0)e^{-t/\tau}
+\frac{1}{\zeta}\int_0^t
e^{-(t-t')/\tau}\eta(t')\,dt',
\end{equation*}
where $\tau=\zeta/G''(r_e)$ characterizes the relaxation
timescale of the horizon radius.
Multiplying both sides of the above equation by
$\delta r_h(0)$ and taking the ensemble average, we obtain
\begin{equation*}
\begin{aligned}
\langle\delta r_h(t)\delta r_h(0)\rangle
={}
\langle[\delta r_h(0)]^2\rangle e^{-t/\tau}+\frac{1}{\zeta}\int_0^t
e^{-(t-t')/\tau}
\langle\eta(t')\delta r_h(0)\rangle\,dt'.
\end{aligned}
\end{equation*}
Since the Gaussian white noise has zero mean and is
statistically independent of the initial fluctuation,
we have $\langle\eta(t')\delta r_h(0)\rangle=0$
for $t'>0$. Consequently, the autocorrelation function
decays exponentially,
\begin{equation}
C(t;T,P)=C(0;T,P)e^{-t/\tau},
\qquad
\tau=\frac{\zeta}{G''(r_e)}.
\end{equation}

In our numerical calculations, we retain the full
nonlinear Langevin equation and set $Q=\zeta=1$.
The initial horizon radii are sampled from a truncated
Gaussian distribution centered at $r_e$ with a width
of $\sigma=0.4$.
The autocorrelation function averaged over the ensemble
is then fitted to $C(t;T,P)\simeq A e^{-t/\tau(T,P)}$
over the interval $0\leq t\leq100$, where $A$ is
a fitting amplitude and $\tau(T,P)$ represents
the effective autocorrelation time.

For each fixed temperature, we vary the pressure
and locate the local maximum of the autocorrelation
time along the isotherm. Similarly, for each fixed
pressure, we vary the temperature and locate the
corresponding local maximum along the isobar.
The respective peak conditions are given by
\begin{equation}
\begin{aligned}
\left(\frac{\partial\tau}{\partial P}\right)_T&=0,
\qquad
\left(\frac{\partial^2\tau}{\partial P^2}\right)_T<0,\\
\left(\frac{\partial\tau}{\partial T}\right)_P&=0,
\qquad
\left(\frac{\partial^2\tau}{\partial T^2}\right)_P<0.
\end{aligned}
\end{equation}
The loci of these maxima define the kinetic crossover
lines along isothermal and isobaric paths, as shown
in Fig.~\ref{Fig12}(a) and Fig.~\ref{Fig12}(b), respectively.

\subsection{Nishikawa line \FxNum{4}}

For each state on a scan, the equation of state fixes the molecular
number density $\rho=1/v$. We obtain the radial distribution function
$g(r;T,\rho)$ from the Percus--Yevick equation of Sec.~\ref{TradialDF} with the
modified Lennard--Jones potential of Sec.~\ref{TMIPBOCP}. The quantity whose local
maximum we track is
\begin{equation}
 S(0;T,P)=1+4\pi\rho\int_0^{R_{\max}}
 \bigl[g(r;T,\rho)-1\bigr]r^2\,dr,\qquad
 R_{\max}=10r_0,\quad r_0=2^{1/6}d .
 \label{fxt:s0}
\end{equation}
Here $r$ is the intermolecular separation. The choice of the upper integration limit
$R_{\max}=10r_0$ is motivated by two considerations.
First, in conventional studies of van der Waals fluids described by the Lennard--Jones potential, an upper integration limit of approximately $6r_0$ is often sufficient for the numerical calculation of the radial distribution function $g(r)$~\cite{BBG,BBH,BBI,BBJ}.
Second, as shown in Fig.~\ref{Fig2} and Fig.~\ref{Fig11}, the radial
distribution functions obtained using the previously
proposed and modified interaction potentials approach
the uncorrelated limit $g(r)=1$ at approximately
$r=6r_0$ and $r=10r_0$, respectively.
We therefore adopt $R_{\max}=10r_0$ in the present
numerical calculations. We used $d=1.93592538$,
$u_0=0.006665354$, and 400 equal radial intervals. The same cutoff
enters the integral equation and Eq.~\eqref{fxt:s0}, with $g(r)=1$
imposed for $r>R_{\max}$. The reported peaks refer to this finite
radial domain and grid. In addition, we refined the peaks by local quadratic interpolation in $\rho$,
using Newton iteration to solve the discretized integral equation.
Starting from $H_{\mathrm{in}}(r)=r$, we used $\alpha=0.99$ and
required $\max_r |H_{\mathrm{out}}-H_{\mathrm{in}}|<10^{-5}$
in the relaxed iteration. To verify that the identified points correspond to
local maxima, we repeated the relaxed iteration at
each peak density $\rho_{\max}$ and at two neighboring
densities $\rho_{\max}\pm4\times10^{-4}/v_c$ along
the same thermodynamic path.
For all 16 markers in Fig.~13(a) and 14 markers in
Fig.~13(b), including the critical point in each panel,
the iterations converged at all three densities,
and the value of $S(0)$ at the central density exceeded
those at the two neighboring densities. 

\paragraph{Panel (a).}
At each fixed temperature, we vary $\rho$ and evaluate
$S(0)$ at pressure $P(T,1/\rho)$. The density at the local maximum,
$\rho_{\mathrm{max}}^{(a)}$, gives the point
$\bigl(T,P(T,1/\rho_{\mathrm{max}}^{(a)})\bigr)$.

\paragraph{Panel (b).}
At each fixed pressure, we vary $\rho$ and update the temperature
$T(P,1/\rho)$. The corresponding point is
$\bigl(T(P,1/\rho_{\mathrm{max}}^{(b)}),P\bigr)$, and the two scans differ because the temperature dependence of $g$ enters the peak condition along an isobar.




\begin{thebibliography}{99}

\bibitem{PA}
R. B. Mann, \emph{Black hole chemistry: The first 15 years}, Int. J. Mod. Phys. D {\bf 34} (2025) 2542001.
\bibitem{PB}
D. Kubiznak, R. B. Mann, and M. Teo, \emph{Black hole chemistry: thermodynamics with Lambda}, Class. Quant. Grav. {\bf 34} (2017) 063001.
\bibitem{PC}
D. Kastor, S. Ray, and J. Traschen, \emph{Enthalpy and the Mechanics of AdS Black Holes}, Class. Quant. Grav. {\bf 26} (2009) 195011.
\bibitem{PD}
B. P. Dolan, \emph{The cosmological constant and the black hole equation of state}, Class. Quant. Grav. {\bf 28} (2011) 125020.
\bibitem{PE}
B. P. Dolan, \emph{Pressure and volume in the first law of black hole thermodynamics}, Class. Quant. Grav. {\bf 28} (2011) 235017.
\bibitem{PF}
D. Kubiznak and R. B. Mann, \emph{P-V criticality of charged AdS black holes}, J. High Energy Phys. {\bf 07} (2012) 033.
\bibitem{PG}
E. Witten, \emph{Anti-de Sitter space and holography}, Adv. Theor. Math. Phys. {\bf 2} (1998) 253.
\bibitem{PH}
A. Chamblin, R. Emparan, C. V. Johnson, and R. C. Myers, \emph{Charged AdS black holes and catastrophic holography}, Phys. Rev. D {\bf 60} (1999) 064018.
\bibitem{PI}
A. Chamblin, R. Emparan, C. V. Johnson, and R. C. Myers, \emph{Holography, thermodynamics and fluctuations of charged AdS black holes}, Phys. Rev. D {\bf 60} (1999) 104026.
%
\bibitem{PJ}
E. Spallucci and A. Smailagic,
\emph{Maxwell's equal-area law for charged Anti-de Sitter
black holes},
Phys. Lett. B {\bf 723} (2013) 436--441.

\bibitem{PK}
S. W. Wei and Y. X. Liu,
\emph{Clapeyron equations and fitting formula of the
coexistence curve in the extended phase space of
charged AdS black holes},
Phys. Rev. D {\bf 91} (2015) 044018.

\bibitem{PL}
S. Q. Lan, J. X. Mo, and W. B. Liu,
\emph{A note on Maxwell's equal area law for black
hole phase transition},
Eur. Phys. J. C {\bf 75} (2015) 419.

\bibitem{PM}
N. Altamirano, D. Kubiznak, and R. B. Mann, \emph{Reentrant phase transition in rotating anti-de Sitter black holes}, Phys. Rev. D {\bf 88} (2013) 101502.
\bibitem{PN}
N. Altamirano, D. Kubiznak, R. B. Mann, and Z. Sherkatghanad, \emph{Kerr-AdS analogue of triple point and solid/liquid/gas phase transition}, Class. Quant. Grav. {\bf 31} (2014) 042001.
\bibitem{PO}
S. W. Wei and Y. X. Liu, \emph{Triple points and phase diagrams in the extended phase space of charged Gauss-Bonnet black holes in AdS space}, Phys. Rev. D {\bf 90} (2014) 044057.
\bibitem{PP}
M. Tavakoli, J. Wu, and R. B. Mann, \emph{Multi-critical Points in Black Hole Phase Transitions}, J. High Energy Phys. {\bf 12} (2022) 117.
\bibitem{PQ}
R. A. Hennigar, R. B. Mann, and E. Tjoa, \emph{Superfluid Black Holes}, Phys. Rev. Lett. {\bf 118} (2017) 021301.


\bibitem{APR}
S. W. Wei, Y. X. Liu, and R. B. Mann, \emph{Black Hole Solutions as Topological Thermodynamic Defects}, Phys. Rev. Lett. {\bf 129} (2022) 191101.

\bibitem{APS}
S. W. Wei and Y. X. Liu,
\emph{Topology of black hole thermodynamics: A brief review},
Sci. China Phys. Mech. Astron. {\bf 69} (2026) 260401.

\bibitem{APT}
C. X. Fang, J. Jiang, and M. Zhang, \emph{Revisiting thermodynamic
topologies of black holes}, J. High Energy Phys. {\bf 01} (2023) 102.

\bibitem{APU}
D. Wu, \emph{Topological classes of rotating black holes}, Phys. Rev. D {\bf 107} (2023) 024024.
\bibitem{APV}
C. H. Liu and J. Wang, \emph{Topological natures of the Gauss-Bonnet black hole in AdS space}, Phys. Rev. D {\bf 107} (2023) 064023.
\bibitem{APW}
R. Li, C. H. Liu, K. Zhang, and J. Wang, \emph{Topology of the landscape and dominant kinetic path for the thermodynamic phase transition of the charged Gauss-Bonnet-AdS black holes}, Phys. Rev. D {\bf 108} (2023) 044004.

\bibitem{APX}
D. Wu, \emph{Classifying topology of consistent thermodynamics of the four-dimensional neutral Lorentzian NUT-charged spacetimes}, Eur. Phys. J. C {\bf 83} (2023) 365.
\bibitem{APY}
Y. Du, H. Li, and X. Zhang, \emph{Topological classes of BTZ black holes},
Symmetry {\bf 16} (2024) 1577.

\bibitem{APZ}
Y. Du and X. Zhang,
\emph{Topological classes of black holes in de-Sitter spacetime},
Eur. Phys. J. C {\bf 83} (2023) 927.

\bibitem{AQA}
C. Fairoos and T. Sharqui,
\emph{Topological nature of black hole solutions in dRGT massive gravity},
Int. J. Mod. Phys. A {\bf 38} (2023) 2350133.
\bibitem{AQB}
J. Sadeghi, S. N. Gashti, M. R. Alipour, and M. A. S. Afshar, \emph{Bardeen black hole thermodynamics from topological perspective},  Ann. Phys. {\bf 455} (2023) 169391.
\bibitem{AQC}
M. S. Ali, H. El Moumni, J. Khalloufi, and K. Masmar,
\emph{Topology of Born-Infeld-AdS black hole phase
transitions: Bulk and CFT sides},
Ann. Phys. {\bf 465} (2024) 169679.

\bibitem{AQD}
D. Chen, Y. He, and J. Tao,
\emph{Topological classes of higher-dimensional black
holes in massive gravity},
Eur. Phys. J. C {\bf 83} (2023) 872.

\bibitem{AQE}
S. W. Wei, Y. X. Liu, and R. B. Mann,
\emph{Universal topological classifications of black hole thermodynamics},
Phys. Rev. D {\bf 110} (2024) L081501.

\bibitem{AQF}
W. Ai and D. Wu,
\emph{$\widetilde{W}^{1+}$ subclass: Extending the topological
classification of black hole thermodynamics},
Phys. Rev. D {\bf 112} (2025) 124024.

\bibitem{AQG}
X. Zhou, C. Lan, and Z.-M. Xu,
\emph{Environment-induced topological reconstruction
of black-hole thermodynamics},
arXiv: 2610.23101 [gr-qc] (2026).

\bibitem{AQH}
S. P. Wu, S. J. Yang, and S. W. Wei,
\emph{Extended thermodynamical topology of black hole},
Eur. Phys. J. C {\bf 85} (2025) 1372.

\bibitem{AQO}
R. Li and J. Wang, \emph{Thermodynamics and kinetics of Hawking-Page phase transition}, Phys. Rev. D {\bf 102} (2020) 024085.
\bibitem{AQP}
R. Li, K. Zhang, and J. Wang, \emph{Thermal dynamic phase transition of Reissner-Nordstr$\ddot{o}$m Anti-de Sitter black holes on free energy landscape}, J. High Energy Phys. {\bf 10} (2020) 090.

\bibitem{AQI}
S. W. Wei and Y. X. Liu,
\emph{Topology of black hole thermodynamics},
Phys. Rev. D {\bf 105} (2022) 104003.

\bibitem{AQJ}
N. C. Bai, L. Li, and J. Tao,
\emph{Topology of black hole thermodynamics in Lovelock gravity},
Phys. Rev. D {\bf 107} (2023) 064015.

\bibitem{AQK}
P. K. Yerra and C. Bhamidipati,
\emph{Topology of black hole thermodynamics in Gauss-Bonnet gravity},
Phys. Rev. D {\bf 105} (2022) 104053.
\bibitem{AQL}
P. K. Yerra, C. Bhamidipati, and S. Mukherji, \emph{Topology of critical points and Hawking-Page transition}, Phys. Rev. D {\bf 106} (2022) 064059.

\bibitem{AQM}
M. Y. Zhang, H. Y. Zhou, H. Chen, H. Hassanabadi,
and Z.-W. Long,
\emph{Topological classification of critical points
for hairy black holes in Lovelock gravity},
Eur. Phys. J. C {\bf 84} (2024) 1251.

\bibitem{AQN}
B. Hazarika and P. J. Phukon,
\emph{Brouwer degree of thermodynamic multicritical
points in black holes},
Eur. Phys. J. C {\bf 86} (2026) 1386.

\bibitem{AQQ}
S. J. Yang, R. Zhou, S. W. Wei, and Y. X. Liu, \emph{Kinetics of a phase transition for a Kerr-AdS black hole on the free-energy landscape}, Phys. Rev. D {\bf 105} (2022) 084030.
\bibitem{AQR}
S. W. Wei, Y. Q. Wang, Y. X. Liu, and R. B. Mann, \emph{Observing dynamic oscillatory behavior of triple points among black hole thermodynamic phase transitions}, Sci. China Phys. Mech. Astron. {\bf 64} (2021) 270411.
\bibitem{AQS}
J. X. Mo and S. Q. Lan, \emph{Dynamic phase transition of charged dilaton black holes}, Chin. Phys. C {\bf 45} (2021) 105106.
\bibitem{AQT}
S. Q. Lan, J. X. Mo, G. Q. Li, and X. B. Xu, \emph{Effects of dark energy on dynamic phase transition of charged AdS black holes}, Phys. Rev. D {\bf 104} (2021) 104032.
\bibitem{AQU}
R. Li, K. Zhang, and J. Wang, \emph{Kinetics and its turnover of Hawking-Page phase transition under the black hole evaporation}, Phys. Rev. D {\bf 104} (2021) 084060.
\bibitem{AQV}
R. Li, K. Zhang, and J. Wang, \emph{Probing black hole microstructure with the kinetic turnover of phase transition}, Phys. Rev. D {\bf 104} (2021) 084076.
\bibitem{AQW}
R. Li and J. Wang, \emph{Kinetics of Hawking-Page phase transition with the non-Markovian effects}, J. High Energy Phys. {\bf 05} (2022) 128.
\bibitem{AQX}
R. Li and J. Wang, \emph{Non-Markovian dynamics of black hole phase transition}, Phys. Rev. D {\bf 106} (2022) 104039.
\bibitem{AQZ}
M. S. Ali, H. El Moumni, J. Khalloufi, and K. Masmar,
\emph{Revisiting the Born-Infeld-AdS black hole phase
structure through Landau theory and free energy
landscape approaches},
Sci. Rep. {\bf 15} (2025) 15425.
\bibitem{BAA}
J. Y. Yang and R. B. Mann, \emph{Dynamic behaviours of black hole phase transitions near quadruple points}, J. High Energy Phys. {\bf 08} (2023) 028.

\bibitem{BAB}
T. Yue and J. Wang,
\emph{Transit time of black holes on generalized free energy landscape},
J. High Energy Phys. {\bf 06} (2025) 080.

\bibitem{BAC}
C. H. Liu and J. Wang, \emph{Path integral and instantons for the dynamical process and phase transition rate of Reissner-Nordstr$\ddot{o}$m-AdS black holes}, Phys. Rev. D {\bf 105} (2022) 104024.
\bibitem{BAD}
C. Liu, R. Li, K. Zhang, and J. Wang, \emph{Generalized free energy and dynamical state transition of the dyonic AdS black hole in the grand canonical ensemble}, J. High Energy Phys. {\bf 11} (2023) 068.

\bibitem{BAE}
Z. M. Xu, \emph{Fokker-Planck equation for black holes in thermal potential},  Phys. Rev. D {\bf 104} (2021) 104022.
\bibitem{BAF}
Z. M. Xu, B. Wu, and W. L. Yang, \emph{Rate of the phase transition for a charged anti-de Sitter black hole}, Sci. China Phys. Mech. Astron. {\bf 66} (2023) 240411.
\bibitem{BAG}
Y. S. Wang, Z. M. Xu, and B. Wu, \emph{Thermodynamic phase transition rate for the third-order Lovelock black hole in diverse dimensions}, Phys. Lett. B {\bf 853} (2024) 138690.
\bibitem{BAH}
C. Ma, P. P. Zhang, B. Wu, and Z. M. Xu, \emph{The Kramers escape rate of phase transitions for the 6-dimensional Gauss-Bonnet AdS black hole with triple phases}, Phys. Lett. B {\bf 861} (2025) 139282.
\bibitem{BAI}
C. Ma, B. Wu, and Z. M. Xu, \emph{Mean first passage time and the Kramers escape rate of phase transitions for the Bardeen-AdS-class black hole}, Chin. Phys. C {\bf 50} (2026) 085103.

\bibitem{BKKAJ}
C. H. Liu and J. Wang, \emph{Stochastic Thermodynamics of Black Hole Phase Transition in Extended Phase Space}, arXiv: 2611.40866 [gr-qc] (2026).

\bibitem{BAJ}
Z. Q. Zhao, Z. Y. Nie, J. F. Zhang, and X. Zhang, \emph{Characterized behaviors of black hole thermodynamics in the supercritical region}, Chin. Phys. Lett. {\bf 42} (2025) 101102.

\bibitem{BAL}
R. Li, K. Zhang, J. Y. Yang, R. B. Mann, and J. Wang, \emph{Critical slowing down of black hole phase transition and kinetic crossover in supercritical regime}, Phys. Rev. D {\bf 112} (2025) 064004.

\bibitem{BAK}
Z. M. Xu and R. B. Mann, \emph{Thermodynamic Supercriticality and Complex Phase Diagram for the AdS Black Hole}, Phys. Rev. Lett. {\bf 136} (2026) 041402.


\bibitem{BAM}
S. C. Wang, X. Y. Li, Y. L. Jin, and L. Li, \emph{Universal Supercritical Thermodynamics for Black Holes}, Research {\bf 9} (2026) 1406.

\bibitem{BAN}
S. W. Wei and Y. X. Liu, \emph{Insight into the microscopic structure of an AdS black hole from thermodynamical phase transition}, Phys. Rev. Lett. {\bf 115} (2015) 111302.
\bibitem{BAO}
S. W. Wei, Y. X. Liu and R. B. Mann, \emph{Repulsive Interactions and Universal Properties of Charged AdS Black Hole Microstructures}, Phys. Rev. Lett. {\bf 123} (2019) 071103.
\bibitem{BAP}
G. Ruppeiner, \emph{Riemannian geometry in thermodynamic fluctuation theory}, Rev. Mod. Phys. {\bf 67} (1995) 605.
\bibitem{BAQ}
G. Ruppeiner, \emph{Thermodynamics: A Riemannian geometric model}, Phys. Rev. {\bf A 20} (1979) 1608.
\bibitem{BAR}
G. Ruppeiner, \emph{Thermodynamic curvature measures interactions}, Am. J. Phys. {\bf 78} (2010) 1170.
\bibitem{BAS}
S. W. Wei, Y. X. Liu and R. B. Mann, \emph{Ruppeiner Geometry, Phase Transitions, and the Microstructure of Charged AdS Black Holes}, Phys. Rev. {\bf D 100} (2019) 124033.
\bibitem{BAT}
S. W. Wei, Y. X. Liu and R. B. Mann, \emph{Novel dual relation and constant in Hawking-Page phase transitions}, Phys. Rev. {\bf D 102} (2020) 104011.
\bibitem{BAU}
Z. M. Xu, B. Wu and W. L. Yang, \emph{Ruppeiner thermodynamic geometry for the Schwarzschild-AdS black hole}, Phys. Rev. {\bf D 101} (2020) 024018.
\bibitem{BAV}
Y. G. Miao and Z. M. Xu, \emph{Thermal molecular potential among micromolecules in charged AdS black holes}, Phys. Rev. {\bf D 98} (2018) 044001.

\bibitem{BAW}
Y. G. Miao and Z. M. Xu, \emph{Interaction potential and thermo-correction to the equation of state for thermally stable Schwarzschild Anti-de Sitter black holes}, Sci. China Phys. Mech. Astron. {\bf 62} (2019) 10412.

\bibitem{BAX}
S. W. Wei, Y. X. Liu and R. B. Mann, \emph{Characteristic interaction potential of black hole molecules from the microscopic interpretation of Ruppeiner geometry}, arXiv: 2108.07655 [gr-qc] (2021).
\bibitem{BAY}
C. H. Liu and J. Wang, \emph{The radial distribution function reveals the underlying mesostructure of the AdS black hole}, J. High Energy Phys. {\bf 10} (2022) 171.

\bibitem{BAZ}
G. de With, \emph{Liquid-State Physical Chemistry Fundamentals, Modeling, and Applications}, Wiley-VCH Press, Germany (2013).

\bibitem{BBA}
J. L. Barrat and J. P. Hansen, \emph{Basic Concepts for Simple and Complex Liquids}, Cambridge University Press, U.K. (2003).

\bibitem{BBC}
K. Nishikawa and I. Tanaka,
\emph{Correlation lengths and density fluctuations in
supercritical states of carbon dioxide},
Chem. Phys. Lett. {\bf 244} (1995) 149.

\bibitem{BBD}
K. Nishikawa, K. Kusano, A. A. Arai, and T. Morita,
\emph{Density fluctuation of a van der Waals fluid
in supercritical state},
J. Chem. Phys. {\bf 118} (2003) 1341.

\bibitem{BBE}
S. Shibuta, H. Imamura, K. Nishikawa, and T. Morita,
\emph{Fluctuational parameters based on the Bhatia--Thornton
theory for supercritical solutions: Application to a
supercritical aqueous solution of $n$-pentane},
Chem. Phys. {\bf 487} (2017) 30.

\bibitem{BBF}
E. A. Ploetz and P. E. Smith,
\emph{Gas or liquid? The supercritical behavior of pure fluids},
J. Phys. Chem. B {\bf 123} (2019) 6554.

\bibitem{BBG}
A. A. Broyles, \emph{Solutions to the Percus-Yevick Equation}, J. Chem. Phys. {\bf 35} (1961) 493.
\bibitem{BBH}
F. Mandel, R. J. Bearman and M. Y. Bearman, \emph{Solutions of the Percus-Yevick Equation for the Lennard-Jones ($6-12$) and Hard-Sphere Potentials}, J. Chem. Phys. {\bf 52} (1970) 3315.
\bibitem{BBI}
A. A. Broyles, \emph{Radial Distribution Functions from the Born-Green Integral Equation}, J. Chem. Phys. {\bf 33} (1960) 456.
\bibitem{BBJ}
J. K. Percus and G. J. Yevick, \emph{Analysis of Classical Statistical Mechanics by Means of Collective Coordinates}, Phys. Rev. {\bf 110} (1958) 1.

 

\end{thebibliography}
\end{document}